%% file: main.tex
\documentclass[10pt]{article} 
\usepackage[preprint]{tmlr}

\usepackage[hyperfootnotes=false]{hyperref}
\usepackage{url}

\newcommand\blfootnote[1]{%
	\begingroup
	\renewcommand\thefootnote{}\footnote{#1}%
	\addtocounter{footnote}{-1}%
	\endgroup
}

\title{Policy Iteration Algorithm for Chen Equation based Decision Making Problems}

\author{\name Motoya Ohnishi \email onishi.motoya.fw@ehime-u.ac.jp \\
		\addr Mathematical Sciences, Ehime University\\
		RIKEN Center for Advanced Intelligence Project}

\def\month{12}  
\def\year{2026} 
\def\openreview{\url{https://openreview.net/forum?id=XXXX}} 
\input{packages} 
\input{macros}

\begin{document}

\maketitle
\blfootnote{Project page: https://sites.google.com/view/chen-eq-pi/}

\begin{abstract}
The Bellman equation underlies dynamic programming and reinforcement learning, but its classical formulation assumes that the objective is additive over time.  The Chen equation was recently proposed to generalize the Bellman equation by replacing the sum of rewards with the tensor product of path signatures, which capture paths' analytic and geometric characteristics.  It is a recursion for the signature of the future path, on which an arbitrary, possibly non-additive functional of the whole trajectory can be evaluated.  This work develops the optimality theory underlying policy iteration based on the Chen equation.  We consider deterministic, infinite-horizon problems whose objective is a functional $F$ of the signature of trajectories generated by policies on signature-augmented states.  Under convergence and attainment assumptions, we prove the existence of a single stationary policy that is optimal from every augmented state, with no continuity, monotonicity, or additivity required of $F$.  We then show that naive greedy policy iteration can fail, and characterize when greedy improvement holds. A {\em stop-aware} policy iteration improves performance monotonically and, under a well-foundedness assumption, attains the optimal value at each augmented state after finitely many iterations.  Deterministic terminating undiscounted and discounted Markov decision processes are special cases of the framework, and in these cases the algorithm reproduces Howard's policy iteration.  Numerical examples illustrate the theoretical results.
\end{abstract}

\input{intro}

\input{relatedwork}

\input{setting}
\input{body}
\input{numerical}
\input{conclusion}
\section*{Acknowledgments}
This work of MO was supported in part by JST CREST, Japan, Grant Number JPMJCR26Q1, and by JSPS KAKENHI, Japan, Grant Number JP25K21157.

\clearpage
\bibliographystyle{tmlr}

\clearpage
\appendix
\input{appendix}

\end{document}

%% file: packages.tex
\usepackage{amsmath,amssymb,amsthm}
\usepackage{ascmac}
\usepackage{bm}
\usepackage{booktabs}
\usepackage{graphicx}
\usepackage{xcolor}
\usepackage{algorithm, algpseudocode}
\usepackage{tikz}
\usetikzlibrary{arrows.meta,decorations.markings}
\graphicspath{{figures/}}
\allowdisplaybreaks[1]

%% file: macros.tex
\theoremstyle{plain}
\newtheorem{theorem}{Theorem}[section]
\newtheorem{lemma}[theorem]{Lemma}
\newtheorem{proposition}[theorem]{Proposition}
\newtheorem{corollary}[theorem]{Corollary}
\theoremstyle{definition}
\newtheorem{definition}[theorem]{Definition}
\newtheorem{assumption}{Assumption}
\newtheorem{example}[theorem]{Example}
\theoremstyle{remark}
\newtheorem{remark}[theorem]{Remark}
\newcommand{\R}{\mathbb{R}}
\newcommand{\N}{\mathbb{N}}
\newcommand{\X}{\mathcal{X}}
\newcommand{\A}{\mathcal{A}}
\newcommand{\Z}{\mathcal{Z}}
\newcommand{\Y}{\mathcal{Y}}
\newcommand{\G}{\mathcal{G}}
\newcommand{\Pol}{\Pi}
\newcommand{\TE}{T(\!(E)\!)}
\newcommand{\one}{\mathbf{1}}
\newcommand{\Sig}{\operatorname{Sig}}
\newcommand{\Sfun}{\mathcal{S}}
\newcommand{\proj}{\mathrm{pr}}
\newcommand{\Len}{\operatorname{Len}}
\newcommand{\Tr}{\mathfrak{T}}
\newcommand{\Opt}{\operatorname{Opt}}
\newcommand{\Paths}{\mathcal{P}}
\DeclareMathOperator*{\argmax}{arg\,max}

%% file: intro.tex
\section{Introduction}
\label{sec:intro}
The Bellman equation \citep{bellman1957dynamic} is the foundation of most planning and reinforcement-learning algorithms \citep{sutton2018reinforcement}.  For a policy $\pi$, the value of a state is the immediate reward plus the value of the next state, $V_\pi(y)=r(y,\pi(y))+\gamma V_\pi(y')$.  The additivity of the objective is what makes this recursion possible, and the classical theory such as existence of stationary optimal policies, the policy improvement theorem, and the finite convergence of policy iteration \citep{howard1960dynamic,puterman1994markov,bertsekas2012dynamic} is built on this property.

Many practical decision making problems, on the other hand, may not be easily characterized by an objective that is additive. Whether a trajectory follows a reference path, visits regions in a prescribed order, or encloses a given signed area depends on the {\em shape} of the whole path, and in general cannot be written as a sum of immediate rewards on the original state space.  The path signature \citep{chen1954iterated,chen1957integration,lyons1998differential} is a natural representation of such objectives.  The signature of a path is the sequence of its iterated integrals; it determines a path of bounded variation up to tree-like equivalence \citep{hambly2010uniqueness}, and continuous functionals of paths can be approximated by linear functionals of signatures \citep{lyons2007differential,chevyrev2016primer}.  Its key algebraic property is Chen's identity: the signature of a concatenation of two paths is the tensor product of their signatures.

The aforementioned objectives may be translated into a sparse terminal reward over a state augmented with the signature of the travelled path; instead, \citet{ohnishi2024signatures} used Chen's identity to generalize the Bellman equation.  Rather than relying on a recursion for the value (or Q) function of a policy, they consider the signature of the path that the policy will generate from the current state (which the authors named {\em path-to-go}), called the {\em S-function}. Chen's identity gives the recursion
\begin{equation}\label{eq:intro-chen}
	\Sfun^\pi(z)=e^{x'-x}\otimes\Sfun^\pi(z'),
\end{equation}
where $x\to x'$ is the transition taken by $\pi$ and $e^{x'-x}$ is the signature of that step.  In this paper, we call \eqref{eq:intro-chen} the {\em Chen equation}.  It reduces to the Bellman equation when the objective is linear in the first signature level (Section~\ref{sec:representation}); in general the tensor product in \eqref{eq:intro-chen} is non-commutative, and the value of a policy is obtained by applying an arbitrary functional $F$ to the signature of the whole path.

Despite this novel formulation, an equation alone does not give an algorithm for decision making problems.  Indeed, policy iteration based on the Bellman equation for Markov decision processes (MDPs) relies on three facts: (i) there is a stationary policy that is optimal from every state; (ii) acting greedily with respect to the value of the current policy does not decrease performance; (iii) it converges to an optimal policy.  Each of these facts is typically proved through additivity, either by decomposing the value into a sum of one-step terms or by using the contraction property derived from the discount factor.  Neither of them is available for the Chen equation with a non-additive $F$.

In this paper, we study under what conditions and with what algorithmic modifications the above (i)--(iii) can also be satisfied for the general decision making problems based on the Chen equation.  In particular, we study deterministic, infinite-horizon problems in which a policy acts on {\em signature-augmented states} $z=(s,x)$ consisting of the current position $x$ and the signature $s$ of the path travelled so far, and the objective is $F$ applied to the signature of the whole trajectory.  We show that our proposed paradigm naturally subsumes terminating undiscounted and discounted MDPs and Howard's policy iteration algorithm for them.

\paragraph{Our contributions.}
The contributions of this work are sixfold: First, we define when a decision making problem is {\em Chen-representable}; deterministic terminating undiscounted MDPs and discounted MDPs are Chen-representable with an objective that is linear in the first signature level (Propositions \ref{prop:terminating} and \ref{prop:discounted}).  Second, under convergence and attainment assumptions, we prove that a single stationary policy on augmented states is optimal from every augmented state, with no continuity, monotonicity, or additivity required of $F$ (Theorem \ref{thm:universal}).  Third, we show that iterating the Chen equation from the identity converges to the S-function without discounting, and the iteration is exact under truncation of the signature (Proposition \ref{prop:evaluation}).  Fourth, we characterize when greedy improvement holds for naive policy iteration for the Chen-equation based problems (Theorem \ref{thm:greedy-equivalence}).  Fifth, we show, on systems whose paths make finitely many moves, a stop-aware policy iteration improves monotonically and reaches optimality at each augmented state in finitely many iterations (Theorems \ref{thm:wf-monotone} and \ref{thm:wf-pointwise}, Corollary \ref{cor:bounded-height}).  Finally, we present simple numerical examples confirming the theoretical results.

\begin{itembox}[l]{\textbf{Key Takeaways}}
	The Chen representable problems subsume deterministic terminating undiscounted and discounted MDPs, and they are not restricted to an objective that satisfies additivity (i.e., the Bellman equation).  A uniformly optimal stationary policy still exists, and our stop-aware policy iteration still satisfies, under certain conditions, monotonic improvement and convergence to an optimal policy; those conditions are naturally met by some MDPs and the iteration reduces to Howard's policy iteration in such cases.  This extension sheds light on which assumptions are essential for these results and to what extent they can be generalized.
	Note this work only considers deterministic, infinite-horizon case.
\end{itembox}

\paragraph{Notation.} Throughout this paper, $\R$ and $\N$ denote the set of the real numbers and the natural numbers ($\{0,1,2,\ldots\}$), respectively.  Other notations are summarized in Table \ref{tab:notation}.
\begin{table}[t]
	\centering
	\caption{Summary of notation.}
	\label{tab:notation}
	\small
	\begin{tabular}{ll}
		\toprule
		symbol & meaning\\
		\midrule
		$E=\R^d$, $E^{\otimes k}$ & ambient space of positions, $k$-th tensor power ($E^{\otimes0}=\R$)\\
		$g=(g^{(0)},g^{(1)},\dots)$ & element of the tensor algebra $\TE$; $g^{(k)}\in E^{\otimes k}$ is its level $k$\\
		$\otimes$, $\one$ & Chen (tensor) product (see \eqref{eq:tensor-product}) and its unit $(1,0,0,\dots)$\\
		$\G$ & group of elements with $g^{(0)}=1$\\
		$e^{v}$ & signature of a straight segment with increment $v\in E$ (see \eqref{eq:segment})\\
		$\Sig(x_0,\dots,x_n)$, $\Sig_\infty(P)$ & signature of a finite / infinite piecewise-linear path\\
		$\mathfrak A(g)$ & signed (L\'evy) area, for $d=2$ (see \eqref{eq:area})\\
		$\proj_{\le M}$ & projection onto levels $0,\dots,M$\\
		$\X$, $\A$, $f$ & sets of positions and actions, and deterministic transition $x'=f(x,a)$\\
		$z=(s,x)\in\Z:=\G\times\X$ & augmented state: past signature $s$, current position $x$\\
		$\Tr(z,a)$ & augmented transition (see \eqref{eq:aug-transition})\\
		$\Pol$ & set of all maps $\Z\to\A$ (stationary policies on augmented states)\\
		$\Sfun^\pi(z)$, $\Sfun^\pi(z,a)$ & S-function: signature of the future path of $\pi$ (after forcing $a$)\\
		$F:\G\to\R$ & objective functional\\
		$V_\pi$, $Q_\pi$, $V$, $Q^*$ & values of $\pi$, optimal values (Definition~\ref{def:values})\\
		$\Opt(z)$ & set of policies optimal at $z$\\
		$H_\pi(z,a)$ & stop-aware score (see \eqref{eq:stop-score})\\
		\bottomrule
	\end{tabular}
\end{table}

%% file: relatedwork.tex
\section{Related work}
\label{sec:related}
Policy iteration was introduced by \citet{howard1960dynamic}, building upon Bellman's dynamic programming framework \citep{bellman1954theory, bellman1957markovian}, which characterizes optimal decision making through the value function and the Bellman optimality equation.  Unlike value iteration, which directly updates the value function, policy iteration alternates between policy evaluation, computing the value function of the current policy, and policy improvement.  Under standard assumptions, this procedure guarantees monotonic improvement and convergence to an optimal policy. For comprehensive theoretical treatments, see \citet{puterman1994markov} and \citet{bertsekas2012dynamic}.

For undiscounted total-reward problems, the existence of stationary optimal policies and the behavior of value and policy iteration are subtle.  They were studied in positive and negative dynamic programming \citep{blackwell1967positive,strauch1966negative} and in stochastic shortest-path problems \citep{bertsekas1991analysis}.  In these settings a policy that is greedy with respect to the value of another policy need not be better, because the decision to terminate can be postponed indefinitely.  The failure of naive greedy improvement in Section \ref{sec:improvement} is the same phenomenon in the signature setting.  Our stop-aware score makes the option of terminating explicit, and our finite-prefix identity is a counterpart of the performance-difference lemma \citep{kakade2002approximately} that does not use additivity.

On the other hand, non-Markovian rewards have also been studied; they are usually handled by augmenting the state with enough information to make the reward Markovian, for instance with automata obtained from temporal-logic specifications or reward machines \citep{bacchus1996rewarding,thiebaux2006decision,icarte2018using}, or by learning such automata \citep{gaon2020reinforcement,toro2019learning}.  Costs on the Koopman operator of the dynamics were studied in \citet{ohnishi2024koopman}.  Risk-sensitive criteria and utilities of the total reward are handled by augmenting the state with the accumulated reward \citep{bauerle2014more}.  Moreover, objectives that are functionals of the state-occupancy measure (general utilities) have been studied with policy-gradient methods \citep{zhang2020variational,barakat2023reinforcement}.

The signature-augmented state of this paper is also a state augmentation; signatures are widely used as features for sequential data \citep{lyons2005sound,gyurko2013extracting,chevyrev2016primer,fermanian2021learning,kidger2019deep}, and signature kernels give access to all levels without truncation \citep{kiraly2019kernels,salvi2021signature}.
In the context of reinforcement learning, signature-augmented states were studied by \citet{kidger2019deep}; however, the additivity of the objective is required because it still relies on the Bellman equation.

Our work is based on the framework developed by \citet{ohnishi2024signatures}, which introduced the S-function and the Chen equation; S-function itself does not depend on the objective $F$, and it is updated by an algebraic rule (Chen's identity), and the same S-function evaluates every $F$.  They studied properties of the Chen equation-based decision making paradigm such as adaptive time steps, efficient propagation of high-level information, robustness over long rollouts, and derived a signature model-predictive controller for path tracking.  Our work is a theoretical continuation.  It develops the optimality theory and the policy-iteration algorithm for the Chen equation in the infinite-horizon setting, and it makes precise in which sense the framework contains the Bellman case.

Note successor features \citep{dayan1993improving,barreto2017successor} share the property that they are not confined to a single objective; nevertheless the objective needs to be linear in fixed features and to satisfy additivity; the S-function extends it to possibly non-additive and non-linear functionals of the path.
Other than this line of work, optimal control theory associated with rough path has been studied (see \citet{lew2026unified,lew2026rough,ashkarian2026pontryagin} for example).

%% file: setting.tex
\section{Problem setting}
\label{sec:setting}

This section introduces all objects used in the paper.  Section \ref{sec:sig} recalls path signatures and writes out the formulas for the first two levels, which are all that is needed to verify the examples.  Section \ref{sec:aug} defines augmented states, policies, S-functions, and the Chen equation.  Section \ref{sec:assumptions} states the standing assumptions and their first consequences.

\subsection{Path signatures}
\label{sec:sig}
We review path signatures; for more details, see \citet{lyons2007differential} for example.
\paragraph{Tensor algebra.}
Let $E=\R^d$ with the Euclidean norm and standard basis $e_1,\dots,e_d$.  We write $\langle\cdot,\cdot\rangle$ for the Euclidean inner product on $E$, i.e.\ $\langle a,b\rangle=\sum_{i=1}^d a_i b_i$.  The $k$-th tensor power $E^{\otimes k}$ is the space of real arrays with $k$ indices $i_1,\dots,i_k\in\{1,\dots,d\}$; we write $g_{i_1\cdots i_k}$ for the entries of $g\in E^{\otimes k}$, and $E^{\otimes0}=\R$. For $a\in E^{\otimes j}$ and $b\in E^{\otimes m}$, the tensor $a\otimes b\in E^{\otimes(j+m)}$ has entries $(a\otimes b)_{i_1\cdots i_{j+m}}=a_{i_1\cdots i_j}\,b_{i_{j+1}\cdots i_{j+m}}$.  We equip each $E^{\otimes k}$ with the projective norm, for which $\|a\otimes b\|\le\|a\|\,\|b\|$ and $\|v^{\otimes k}\|=\|v\|^k$ for $v\in E$.  The {\em extended tensor algebra} is the space of formal series
\[
\TE=\prod_{k\ge0}E^{\otimes k},\qquad g=(g^{(0)},g^{(1)},g^{(2)},\dots),\quad g^{(k)}\in E^{\otimes k},
\]
and $g^{(k)}$ is called the {\em level $k$} of $g$.  Addition and scalar multiplication are defined levelwise, $(g+h)^{(k)}:=g^{(k)}+h^{(k)}$ and $(\lambda g)^{(k)}:=\lambda g^{(k)}$.  The product of $g,h\in\TE$ is given by
\begin{equation}\label{eq:tensor-product}
	(g\otimes h)^{(k)}:=\sum_{j=0}^{k}g^{(j)}\otimes h^{(k-j)},\qquad k\ge0 .
\end{equation}
Its unit is $\one:=(1,0,0,\dots)$.  For elements with $g^{(0)}=h^{(0)}=1$, the first three levels read
\begin{equation}\label{eq:product-low}
	(g\otimes h)^{(0)}=1,\qquad
	(g\otimes h)^{(1)}=g^{(1)}+h^{(1)},\qquad
	(g\otimes h)^{(2)}=g^{(2)}+g^{(1)}\otimes h^{(1)}+h^{(2)} .
\end{equation}
Level one is {\em additive}; this is the part of the theory that will reproduce the Bellman equation. Level two contains the cross term $g^{(1)}\otimes h^{(1)}$, which depends on the {\em order} of the factors; in general $g\otimes h\neq h\otimes g$.

\paragraph{The group $\G$ and its topology.}
Let
\[
\G:=\{g\in\TE:\ g^{(0)}=1\}.
\]
$\G$ is closed under $\otimes$ by \eqref{eq:product-low}.  Every $g\in\G$ is invertible: writing $g=\one+h$ with $h^{(0)}=0$, the series
\[
g^{-1}:=\sum_{m\ge0}(-h)^{\otimes m}
\]
is well defined, because $h^{\otimes m}$ has no component below level $m$ (since $h^{(0)}=0$), so level $k$ of the series is the finite sum $\sum_{m=0}^{k}\bigl((-h)^{\otimes m}\bigr)^{(k)}$.  For instance,
\begin{equation*}
	(g^{-1})^{(1)}=-h^{(1)}=-g^{(1)},\qquad (g^{-1})^{(2)}=-h^{(2)}+h^{(1)}\otimes h^{(1)}=-g^{(2)}+g^{(1)}\otimes g^{(1)},
\end{equation*}
and one checks with \eqref{eq:product-low} that $(g\otimes g^{-1})^{(2)}=g^{(2)}-g^{(1)}\otimes g^{(1)}-g^{(2)}+g^{(1)}\otimes g^{(1)}=0$.  A telescoping argument shows that $g^{-1}$ is indeed the inverse of $g$.  We equip $\TE$ with the product topology: $g_n\to g$ means $g_n^{(k)}\to g^{(k)}$ in $E^{\otimes k}$ for \emph{every} $k$.  Multiplication and inversion are continuous on $\G$ in this topology, because each level of $g\otimes h$ and of $g^{-1}$ is a polynomial in finitely many levels of the arguments.  For $M\ge0$, the projection $\proj_{\le M}g:=(g^{(0)},\dots,g^{(M)})$ maps $\TE$ onto the \emph{truncated} tensor algebra $T^{(M)}(E)$, whose product is \eqref{eq:tensor-product} restricted to $k\le M$.

\paragraph{Signatures of piecewise-linear paths.}
For a path $X:[0,T]\to E$ of bounded variation, the signature is the sequence of iterated integrals
\[
\Sig(X)^{(k)}=\int_{0<t_1<\cdots<t_k<T}\mathrm dX_{t_1}\otimes\cdots\otimes\mathrm dX_{t_k},\qquad \Sig(X)^{(0)}=1
\]
\citep{lyons2007differential}.  For a straight segment $X_t=x+tv$, $t\in[0,1]$, we have $\mathrm dX_t=v\,\mathrm dt$, and the iterated integral equals $v^{\otimes k}$ times the volume $1/k!$ of the simplex $\{0<t_1<\dots<t_k<1\}$.  Hence the signature of a segment with increment $v$ is
\begin{equation}\label{eq:segment}
	e^{v}:=\sum_{k\ge0}\frac{v^{\otimes k}}{k!}=\Bigl(1,\ v,\ \tfrac12 v\otimes v,\ \tfrac16 v\otimes v\otimes v,\ \dots\Bigr)\in\G,\qquad e^{0}=\one .
\end{equation}
{\em Chen's identity} \citep{chen1954iterated, chen1957integration} states that the signature of a concatenation $P*Q$ (first $P$, then $Q$) is $\Sig(P*Q)=\Sig(P)\otimes\Sig(Q)$.  Consequently, the signature of the piecewise-linear path through $x_0,x_1,\dots,x_n$, with increments $v_i:=x_i-x_{i-1}$, is
\begin{equation}\label{eq:pl-signature}
	\Sig(x_0,\dots,x_n)=e^{v_1}\otimes e^{v_2}\otimes\cdots\otimes e^{v_n},\qquad \Sig(x_0)=\one .
\end{equation}
Expanding with \eqref{eq:product-low} and \eqref{eq:segment} gives the first two levels explicitly:
\begin{equation}\label{eq:pl-low}
	\Sig(x_0,\dots,x_n)^{(1)}=\sum_{i=1}^{n}v_i=x_n-x_0,\qquad
	\Sig(x_0,\dots,x_n)^{(2)}=\sum_{1\le i<j\le n}v_i\otimes v_j+\frac12\sum_{i=1}^{n}v_i\otimes v_i .
\end{equation}
Level one is the total displacement.  Level two records in which order the increments occurred.

\paragraph{Signed area.}
Let $d=2$. The {\em signed (L\'evy) area} of $g\in\G$ is the antisymmetric part of level two,
\begin{equation}\label{eq:area}
	\mathfrak A(g):=\tfrac12\bigl(g^{(2)}_{12}-g^{(2)}_{21}\bigr).
\end{equation}
Since $v\otimes v$ is symmetric, only the first sum in \eqref{eq:pl-low} contributes, and
\[
\mathfrak A\bigl(\Sig(x_0,\dots,x_n)\bigr)=\frac12\sum_{1\le i<j\le n}\bigl(v_{i,1}v_{j,2}-v_{i,2}v_{j,1}\bigr),
\]
where $v_{i,1},v_{i,2}$ are the coordinates of $v_i$.  For a closed polygon this is the enclosed area, counted positively for counterclockwise orientation.  For example, the path ``right, then up'' $(0,0)\to(1,0)\to(1,1)$ has $v_1=(1,0)$, $v_2=(0,1)$ and area $\tfrac12(1\cdot1-0\cdot0)=+\tfrac12$, while ``up, then right'' has area $-\tfrac12$; both have the same level one $(1,1)$.  Taking the antisymmetric part of the level-two formula in \eqref{eq:product-low} gives the \emph{composition rule for the area}:
\begin{equation}\label{eq:area-composition}
	\mathfrak A(g\otimes h)=\mathfrak A(g)+\mathfrak A(h)+\tfrac12\bigl(g^{(1)}_1h^{(1)}_2-g^{(1)}_2h^{(1)}_1\bigr).
\end{equation}
The last term is not a function of $g^{(1)}+h^{(1)}$ alone, which is why the area cannot be accumulated as an additive reward on positions.

\begin{definition}[Signature of an infinite path]\label{def:infinite-signature}
	Let $P=(x_0,x_1,\dots)$ be an infinite sequence in $E$, and let $p_n(P):=\Sig(x_0,\dots,x_n)$ be the signature of its first $n$ steps ($p_0=\one$).  If $p_n(P)$ converges in $\G$ as $n\to\infty$, i.e., every level converges (along the full sequence of prefixes, not merely a subsequence), the limit is denoted
	\[
	\Sig_\infty(P):=\lim_{n\to\infty}p_n(P).
	\]
\end{definition}

\begin{lemma}[Tails of a convergent path]\label{lem:tail}
	Suppose $\Sig_\infty(P)$ exists.  For each $n$, let $P_{\ge n}:=(x_n,x_{n+1},\dots)$ be the tail of $P$ starting at time $n$. Then $\Sig_\infty(P_{\ge n})$ exists,
	\begin{equation}\label{eq:tail-split}
		\Sig_\infty(P)=p_n(P)\otimes\Sig_\infty(P_{\ge n}),
	\end{equation}
	and $q_n:=\Sig_\infty(P_{\ge n})\to\one$ as $n\to\infty$.
\end{lemma}
\begin{proof}
	Fix $n$.  For every $m>n$, the path through $x_0,\dots,x_m$ is the concatenation of the path through $x_0,\dots,x_n$ and the path through $x_n,\dots,x_m$.  By Chen's identity \eqref{eq:pl-signature},
	\[
	p_m(P)=p_n(P)\otimes\Sig(x_n,\dots,x_m),\qquad\text{equivalently}\qquad \Sig(x_n,\dots,x_m)=p_n(P)^{-1}\otimes p_m(P).
	\]
	The left factor $p_n(P)^{-1}$ does not depend on $m$, and $p_m(P)\to\Sig_\infty(P)$ as $m\to\infty$.  By continuity of multiplication, $\Sig(x_n,\dots,x_m)\to p_n(P)^{-1}\otimes\Sig_\infty(P)$.  But $\Sig(x_n,\dots,x_m)$ is exactly the $(m-n)$-th prefix signature of $P_{\ge n}$, so $\Sig_\infty(P_{\ge n})$ exists and equals $q_n=p_n(P)^{-1}\otimes\Sig_\infty(P)$.  Multiplying by $p_n(P)$ on the left gives \eqref{eq:tail-split}.  Finally, as $n\to\infty$, $p_n(P)\to\Sig_\infty(P)$, hence $p_n(P)^{-1}\to\Sig_\infty(P)^{-1}$ by continuity of inversion, and $q_n=p_n(P)^{-1}\otimes\Sig_\infty(P)\to\Sig_\infty(P)^{-1}\otimes\Sig_\infty(P)=\one$.
\end{proof}

\begin{lemma}[Finite length suffices]\label{lem:finite-length}
	Let $\Len(P):=\sum_{n\ge0}\|x_{n+1}-x_n\|$.  If $\Len(P)<\infty$, then $\Sig_\infty(P)$ exists and $\|\Sig_\infty(P)^{(k)}\|\le\Len(P)^k/k!$ for every $k$.  More generally, for every $n$, $\|\Sig_\infty(P_{\ge n})^{(k)}\|\le\ell_n^k/k!$ with $\ell_n:=\sum_{j\ge n}\|x_{j+1}-x_j\|$.
\end{lemma}
\noindent The proof is a standard estimate \citep{lyons2007differential}; it is written out in Appendix~\ref{app:proofs-setting}.  The converse is false: a convergent signature does not imply finite length.

\subsection{Augmented states, policies, and the Chen equation}
\label{sec:aug}

Let $\X\subseteq E$ be a nonempty set of {\em positions}, $\A$ a nonempty set of actions, and $f:\X\times\A\to\X$ a deterministic transition map.  An action $a$ is a {\em self-loop} at $x$ if $f(x,a)=x$, and a {\em move} at $x$ otherwise. Each transition $x\to f(x,a)$ is embedded as the straight segment between the two positions, whose signature is $e^{f(x,a)-x}$; a self-loop has signature $e^{0}=\one$ and therefore never changes any signature.

\begin{definition}[Augmented state]\label{def:augmented}
	An {\em augmented state} is a pair $z=(s,x)\in\Z:=\G\times\X$, where $x$ is the current position and $s$ is the signature of the path travelled so far.  Taking action $a$ in $z$ leads to
	\begin{equation}\label{eq:aug-transition}
		\Tr(z,a):=\bigl(s\otimes e^{f(x,a)-x},\ f(x,a)\bigr).
	\end{equation}
	If $a$ is a self-loop at $x$, then $e^{f(x,a)-x}=\one$ and $\Tr(z,a)=z$.
\end{definition}

The update of $s$ in \eqref{eq:aug-transition} is Chen's identity: if $s=\Sig(x_0,\dots,x_n)$ and $x_n=x$, then $s\otimes e^{f(x,a)-x}=\Sig(x_0,\dots,x_n,f(x,a))$.  Thus, starting from $(\one,x_0)$, the first component of the augmented state at time $n$ is always the signature of the actual path $x_0,\dots,x_n$.  We allow an arbitrary initial $s$ so that values can be defined at every augmented state.

\begin{definition}[Policies, trajectories, S-function]\label{def:policy}
	Let $\Pol$ be the set of {\em all} maps $\pi:\Z\to\A$; no measurability or continuity is required.  From $z_0=(s_0,x_0)\in\Z$, a policy generates the trajectory
	\[
	a_n:=\pi(z_n),\qquad z_{n+1}:=\Tr(z_n,a_n),\qquad z_n=(s_n,x_n),
	\]
	and by induction $s_n=s_0\otimes\Sig(x_0,\dots,x_n)$.  We call $(x_n)_{n\ge0}$ the {\em path-to-go} of $\pi$ from $z_0$.  If its signature exists, the {\em S-function} of $\pi$ at $z_0$ is
	\[
	\Sfun^\pi(z_0):=\Sig_\infty\bigl((x_n)_{n\ge0}\bigr).
	\]
	For $a\in\A$, with some abuse of notation, $\Sfun^\pi(z_0,a)$ denotes the signature of the path generated by taking $a$ at $z_0$ (once) and following $\pi$ afterwards.
\end{definition}

Here, the terms ``path-to-go'' and ``S-function'' were introduced in \citet{ohnishi2024signatures}; our work focuses on deterministic and infinite-horizon case.
The S-function satisfies (deterministic and infinite-horizon case of) the {\em Chen equation} of \citet{ohnishi2024signatures}:

\begin{proposition}[Chen equation]\label{prop:chen-equation}
	Let $z=(s,x)$, $a\in\A$, $x'=f(x,a)$, and $z'=\Tr(z,a)$.  If the signatures below exist, then
	\begin{equation}\label{eq:chen-equation}
		\Sfun^\pi(z,a)=e^{x'-x}\otimes\Sfun^\pi(z'),\qquad\text{and in particular}\qquad \Sfun^\pi(z)=e^{x'-x}\otimes\Sfun^\pi(z')\ \text{ for }a=\pi(z).
	\end{equation}
\end{proposition}
\begin{proof}
	Taking $a$ at $z$ and then following $\pi$ produces the path $P=(x,x',x_2,x_3,\dots)$, where $(x',x_2,\dots)$ is the path generated by $\pi$ from the augmented state $z'$; this is because the trajectory after the first step is determined by the policy and the current augmented state only, and the current augmented state after the first step is $z'$.  Lemma \ref{lem:tail} with $n=1$ gives $\Sig_\infty(P)=p_1(P)\otimes\Sig_\infty(P_{\ge1})$, with $p_1(P)=\Sig(x,x')=e^{x'-x}$ and $\Sig_\infty(P_{\ge1})=\Sfun^\pi(z')$.  For $a=\pi(z)$, ``taking $a$ once and then following $\pi$'' is the same as following $\pi$, so $\Sfun^\pi(z,\pi(z))=\Sfun^\pi(z)$.
\end{proof}

\begin{definition}[Objective and values]\label{def:values}
	Fix a functional $F:\G\to\R$.  The {\em value} of $\pi$ at $z=(s,x)$ and its {\em action-conditioned value} are
	\begin{equation*}
		V_\pi(z):=F\bigl(s\otimes\Sfun^\pi(z)\bigr),\qquad Q_\pi(z,a):=F\bigl(s\otimes\Sfun^\pi(z,a)\bigr).
	\end{equation*}
	The {\em optimal value}, the optimal action-conditioned value, and the set of policies optimal at $z$ are
	\[
	V(z):=\sup_{\pi\in\Pol}V_\pi(z),\qquad Q^*(z,a):=V\bigl(\Tr(z,a)\bigr),\qquad \Opt(z):=\{\pi\in\Pol: V_\pi(z)=V(z)\}.
	\]
\end{definition}

The argument of $F$ in $V_\pi(z)$ is $s\otimes\Sfun^\pi(z)$, i.e., by Chen's identity, the signature of the {\em entire} trajectory: the past (summarized by $s$) followed by the future generated by $\pi$.  No structure is assumed on $F$.  The following identity, which replaces ``reward plus next value'' in the Bellman equation, is used throughout.

\begin{lemma}[One-step identity]\label{lem:one-step}
	For all $\pi$, $z$, $a$ (whenever the signatures exist),
	\begin{equation}\label{eq:Q-equals-V}
		Q_\pi(z,a)=V_\pi\bigl(\Tr(z,a)\bigr),\qquad V_\pi(z)=Q_\pi\bigl(z,\pi(z)\bigr)=V_\pi\bigl(\Tr(z,\pi(z))\bigr).
	\end{equation}
	In words, the value of a policy is constant along its own trajectory.
\end{lemma}
\begin{proof}
	Let $z=(s,x)$, $x'=f(x,a)$, and $z'=\Tr(z,a)=(s',x')$ with $s'=s\otimes e^{x'-x}$. By \eqref{eq:chen-equation} and associativity of $\otimes$,
	\[
	Q_\pi(z,a)=F\bigl(s\otimes e^{x'-x}\otimes\Sfun^\pi(z')\bigr)=F\bigl(s'\otimes\Sfun^\pi(z')\bigr)=V_\pi(z').
	\]
	The second identity is the case $a=\pi(z)$.
\end{proof}

\begin{example}[Additive case]
	If $F(g)=\langle c,g^{(1)}\rangle$ for a fixed $c\in E$, then by \eqref{eq:pl-low}, $V_\pi(z)=\langle c,s^{(1)}\rangle+\langle c,x_\infty-x\rangle$, where $x_\infty=\lim x_n$ is assumed to exist.  Writing $r(x,a):=\langle c,f(x,a)-x\rangle$, this is the past contribution plus $\sum_n r(x_n,a_n)$, and \eqref{eq:Q-equals-V} becomes the undiscounted Bellman equation. Section~\ref{sec:representation} makes this precise.
\end{example}

\subsection{Standing assumptions and their implications}
\label{sec:assumptions}

\begin{assumption}[Universal signature convergence]\label{ass:convergence}
	For every $z\in\Z$ and every $\pi\in\Pol$, the path-to-go of $\pi$ from $z$ has a signature $\Sig_\infty$ (Definition \ref{def:infinite-signature}).
\end{assumption}

\begin{assumption}[Attainment]\label{ass:attainment}
	For every $z\in\Z$, $V(z)<\infty$ and $\Opt(z)\neq\varnothing$.
\end{assumption}

Under Assumption \ref{ass:convergence}, $\Sfun^\pi(z)$ and $\Sfun^\pi(z,a)$ exist for all $\pi,z,a$, so all quantities in Definition \ref{def:values} are well defined.  Assumption \ref{ass:convergence} quantifies over {\em all} policies in $\Pol$.  This is different from restricting attention to the policies whose signatures happen to converge: the proofs below build new policies by splicing pieces of different policies, and the universal form guarantees that the spliced policy is again admissible.  The main structural consequence is the absence of cycles.

\begin{lemma}[No cycles among distinct positions]\label{lem:no-cycle}
	Under Assumption \ref{ass:convergence}, there is no sequence
	\[
	x_0\xrightarrow{a_0}x_1\xrightarrow{a_1}\cdots\xrightarrow{a_{k-1}}x_k=x_0
	\]
	with $f(x_i,a_i)=x_{i+1}$ for all $i$ and $x_1\ne x_0$.  Consequently, once a move $x\to x'\ne x$ has been made, no sequence of actions ever returns to $x$.
\end{lemma}
\begin{proof}
	Suppose such a cycle exists.  If some position appears twice among $x_0,\dots,x_{k-1}$, cut out the part between the two occurrences; repeating this, we obtain a cycle in which $x_0,\dots,x_{k-1}$ are pairwise distinct and $k\ge2$ (because $x_1\neq x_0$).  Define $\pi(s,x_i):=a_i$ for $i=0,\dots,k-1$ and every $s\in\G$, and choose $\pi$ arbitrarily elsewhere; this is a valid element of $\Pol$ because the $x_i$s are distinct.  From $(\one,x_0)$, $\pi$ traverses the cycle forever: $x_n=x_{n\bmod k}$. By \eqref{eq:pl-low}, level one of the $n$-th prefix signature is $x_n-x_0$.  It equals $0$ when $n$ is a multiple of $k$ and $x_1-x_0\neq0$ when $n\equiv1\pmod k$.  Hence level one has two different accumulation points and does not converge, contradicting Assumption \ref{ass:convergence}.  For the second claim, if some action sequence admits a return $x\to x'\to\cdots\to x$, it can create such a cycle.
\end{proof}

Lemma \ref{lem:no-cycle} shows how strong Assumption \ref{ass:convergence} is.  Self-loops, on the other hand, are allowed, and they model {\em stopping}.  If a policy takes a self-loop $a$ at $z$, then $\Tr(z,a)=z$, so the policy sees the same augmented state again, takes the same action again, and stays at $z$ forever; its future signature is $\one\otimes\one\otimes\cdots=\one$, and its value is $F(s)$.  The next lemma describes exactly which future paths policies can realize.

\begin{lemma}[Realizable futures]\label{lem:realizable}
	Suppose Assumption \ref{ass:convergence} holds.  For $x\in\X$, let $\Paths(x)$ be the set of position sequences $(x_n)_{n\ge0}$ with $x_0=x$ and $x_{n+1}=f(x_n,a_n)$ for some actions $a_n$, which have the property that, once a self-loop occurs ($x_{m+1}=x_m$), the sequence stays constant ($x_n=x_m$ for all $n\ge m$).  Then, for every $s\in\G$, the set of paths-to-go generated from $(s,x)$ by policies in $\Pol$ is exactly $\Paths(x)$.  In particular,
	\begin{equation}\label{eq:open-loop}
		V(s,x)=\sup_{P\in\Paths(x)}F\bigl(s\otimes\Sig_\infty(P)\bigr).
	\end{equation}
\end{lemma}
\begin{proof}
	{\em Generated paths belong to $\Paths(x)$.} The path of a policy obviously follows the dynamics.  If the policy takes a self-loop at time $m$, then $z_{m+1}=z_m$, so it takes the same action at time $m+1$, and so on; the path is constant from time $m$.
	
	{\em Every $P\in\Paths(x)$ is generated by some policy.} Let $P\in\Paths(x)$ with actions $(a_n)$, and let $m\in\N\cup\{\infty\}$ be the first time with $x_{m+1}=x_m$.  Before $m$, every step is a move, so by Lemma \ref{lem:no-cycle} the positions $x_0,x_1,\dots,x_m$ are pairwise distinct; hence so are the augmented states $z_0,\dots,z_m$ along $P$ (their second components differ).  Therefore the prescription $\pi(z_n):=a_n$ for $n\le m$ (and arbitrary elsewhere) is consistent, defines an element of $\Pol$, and generates $P$; if $m<\infty$, after time $m$ the policy repeats the self-loop $a_m$ at $z_m$, as $P$ does.
	
	Formula \eqref{eq:open-loop} follows because $V_\pi(s,x)=F(s\otimes\Sig_\infty(P))$ for the path $P$ generated by $\pi$.
\end{proof}

\begin{lemma}[Exact truncation]\label{lem:truncation}
	Suppose $F=F_M\circ\proj_{\le M}$ for some level $M$ and some function $F_M$ on $T^{(M)}(E)$.  Then:
	\begin{enumerate}
		\item for all $g,h\in\G$, $\proj_{\le M}(g\otimes h)=\proj_{\le M}(g)\otimes_M\proj_{\le M}(h)$, where $\otimes_M$ is the product of $T^{(M)}(E)$;
		\item $V(s,x)$ depends on $s$ only through $\proj_{\le M}(s)$;
		\item if $\pi(s,x)$ depends on $s$ only through $\proj_{\le M}(s)$, so do the trajectory of $\pi$ from $(s,x)$ and $V_\pi(s,x)$, and $\proj_{\le M}\Sfun^\pi$ satisfies the Chen equation \eqref{eq:chen-equation} in $T^{(M)}(E)$ with no approximation error.
	\end{enumerate}
\end{lemma}
\begin{proof}
	1. By \eqref{eq:tensor-product}, $(g\otimes h)^{(k)}$ involves only $g^{(j)},h^{(k-j)}$ with $j\le k$; for $k\le M$ these are levels $\le M$.
	
	2. By \eqref{eq:open-loop} and 1.,
	$V(s,x)=\sup_{P\in\Paths(x)}F_M\bigl(\proj_{\le M}(s)\otimes_M\proj_{\le M}\Sig_\infty(P)\bigr)$, and $\Paths(x)$ does not depend on $s$.
	
	3. By 1., $\proj_{\le M}(s_{n+1})=\proj_{\le M}(s_n)\otimes_M\proj_{\le M}(e^{x_{n+1}-x_n})$, so $\proj_{\le M}(s_n)$ is determined by $\proj_{\le M}(s_0)$ and the positions; by induction the actions and positions depend on $s_0$ only through $\proj_{\le M}(s_0)$.  Projecting \eqref{eq:chen-equation} with 1. gives the truncated Chen equation, which is an identity, not an approximation.
\end{proof}

Lemma \ref{lem:truncation} justifies computing with signatures truncated at level $M$ whenever $F$ depends only on the first $M$ levels: truncation then introduces no error, and in particular no error accumulates along the recursion.  A truncation error arises only when $F$ itself is approximated by a function of finitely many levels.

%% file: body.tex
\section{Chen-representable problems and the Bellman case}
\label{sec:representation}

This section makes precise which decision problems the framework covers. The point is to separate two questions. The first is whether a problem can be {\em written} as a Chen problem; then the theory of Sections \ref{sec:existence}--\ref{sec:stop-aware} applies. The second is whether the resulting problem genuinely needs the signature.

We give the general definition of a {\em deterministic infinite-horizon path-objective problem}.
\begin{definition}[Deterministic infinite-horizon path-objective problem]\label{def:path-problem}
	A \emph{path-objective problem} $\mathfrak D=(\Y,\A,g,\Phi)$ consists of a nonempty set $\Y$ of states, an action set $\A$, a transition map $g:\Y\times\A\to\Y$, and an objective $\Phi$ that assigns a value $\Phi(y_0,\mathbf a)\in\R$ to every initial state $y_0$ and every infinite action sequence $\mathbf a=(a_n)_{n\ge0}$. The problem is to maximize $\Phi(y_0,\cdot)$ over action sequences.
\end{definition}
Now, in this paper, our focus is on the set of problems having the following {\em Chen representation}.
\begin{definition}[Chen representation]\label{def:chen-rep}
	Given $\mathfrak D$, consider
	\begin{itemize}
		\item an injective map $\iota:\Y\to\R^{d_Y}$ (coordinates of states),
		\item an output increment $\omega:\Y\times\A\to\R^{d_W}$ (e.g., rewards or features), and
		\item a functional $F:\G\to\R$ on $\G\subset T(\!(\R^{d_Y+d_W})\!)$.
	\end{itemize}
	Define positions $x=(\iota(y),w)\in\R^{d_Y+d_W}$, the position set $\X:=\iota(\Y)\times\R^{d_W}$, and the transition
	\[
	f\bigl((\iota(y),w),a\bigr):=\bigl(\iota(g(y,a)),\ w+\omega(y,a)\bigr).
	\]
	The tuple $(\iota, \omega, F)$ is called a {\em Chen representation} of $\mathfrak D$ if
	(i) Assumption \ref{ass:convergence} holds for $(\X,\A,f)$, and (ii) for every $y_0$ and every $\mathbf a$, $\Phi(y_0,\mathbf a)=F\bigl(\Sig_\infty((x_n)_{n\ge0})\bigr)$, where $x_0=(\iota(y_0),0)$ and $x_{n+1}=f(x_n,a_n)$.
\end{definition}

The coordinates $w$ are passive outputs: they do not influence the dynamics of $y$, but they are part of the path whose signature is taken, so that, e.g., level one of the signature contains the accumulated output $w_\infty-w_0$. The history of the problem (i.e., path information) enters only through the signature.  This restriction matters: if arbitrary histories could be used as states, every history-dependent objective would be trivially ``representable''; we see in later sections that this Chen representation makes policy iterations through dynamic programming possible.

Under (ii), the optimal value of $\mathfrak D$ from $y_0$ equals $V\bigl(\one,(\iota(y_0),0)\bigr)$. Indeed, by Lemma \ref{lem:realizable} policies realize exactly the paths in $\Paths(x_0)$.  Each such path is generated by an action sequence (repeat the self-loop after it occurs), and conversely the path of any action sequence agrees in signature with an element of $\Paths(x_0)$: deleting self-loops that are followed by further moves does not change the signature, because a self-loop contributes the factor $e^{0}=\one$.

\subsection{Bellman problems are Chen-representable}

\begin{proposition}[Terminating undiscounted MDPs]\label{prop:terminating}
	Let $\Y$ and $\A$ be finite, $r:\Y\times\A\to\R$, and let $\mathcal T\subset\Y$ be a set of absorbing states with $g(y,a)=y$ and $r(y,a)=0$ for $y\in\mathcal T$.  Assume that every action sequence reaches $\mathcal T$ from every initial state.  Let $\Phi(y_0,\mathbf a)=\sum_{n\ge0}r(y_n,a_n)$.  Then an injective $\iota$, $\omega:=r$ ($d_W=1$), and
	\[
	F(g):=\langle e_w,g^{(1)}\rangle\quad\text{(the $w$-coordinate of level one)}
	\]
	form a Chen representation.  In it, every path makes at most $D:=|\Y\setminus\mathcal T|$ moves, and
	\[
	V\bigl(s,(\iota(y),w)\bigr)=\langle e_w,s^{(1)}\rangle+v^*(y),
	\]
	where $v^*(y)$ is the optimal total reward of the MDP from $y$.
\end{proposition}

\begin{proposition}[Discounted MDPs]\label{prop:discounted}
	Let $\Y,\A$ be finite, $r:\Y\times\A\to\R$, $\gamma\in(0,1)$, and $\Phi(y_0,\mathbf a)=\sum_{n\ge0}\gamma^n r(y_n,a_n)$.  Consider the time-augmented state space $\Y\times\N$, and use the same symbol $g$ for the augmented dynamics defined by
	$g((y,n),a):=(g(y,a),n+1)$.  Let $\iota_0:\Y\to\R^{d_0}$ be injective, and set
	\[
	\iota(y,n):=\bigl(\gamma^n\iota_0(y),\ \gamma^n\bigr)\in\R^{d_0+1},\qquad \omega((y,n),a):=\gamma^n r(y,a),\qquad F(g):=\langle e_w,g^{(1)}\rangle .
	\]
	This is a Chen representation, every path generated by any policy has finite length, and
	\[
	V\bigl(s,(\iota(y,n),w)\bigr)=\langle e_w,s^{(1)}\rangle+\gamma^n v^*_\gamma(y),
	\]
	where $v^*_\gamma$ is the optimal discounted value.  Moreover, a stationary policy on $\Y$ that is optimal for the discounted MDP, lifted to augmented states, is optimal from every augmented state.
\end{proposition}

The proofs are in Appendix \ref{app:proofs-representation}; the key computations are as follows.  In both cases $F$ reads off level one, and level one is additive \eqref{eq:pl-low}: $\langle e_w,\Sig_\infty(P)^{(1)}\rangle=w_\infty-w_0=\sum_n\omega_n$.  This sum equals $\sum_nr(y_n,a_n)$ in Proposition \ref{prop:terminating} and $\sum_n\gamma^nr(y_n,a_n)$ in Proposition \ref{prop:discounted}. The scalar clock $\gamma^n$ plays two roles in Proposition \ref{prop:discounted}.  It makes the time-augmented state injective, and it shrinks every increment by the factor $\gamma^n$, so that every path has finite length and Assumption \ref{ass:convergence} holds by Lemma \ref{lem:finite-length}, {\em even though the original MDP may have cycles}.

In both propositions, $F$ is linear and depends only on level one.  This is the precise sense in which the Chen equation contains the Bellman equation: restricted to level one, the Chen product \eqref{eq:product-low} is addition, and the Chen equation \eqref{eq:chen-equation} becomes the Bellman equation for the accumulated output $w$.

\subsection{An objective that requires the second level}

Let $\X=\{0,\dots,n\}^2\subset\R^2$ (lattice positions) and $\A=\{\mathrm S,\mathrm R,\mathrm U\}$. Action $\mathrm R$ increases the first coordinate by one and $\mathrm U$ increases the second coordinate by one; any transition that would leave the lattice is instead a self-loop.  Action $\mathrm S$ is always a self-loop (``stop'').  Paths start at the origin.  For $\tau\in\R$ and $\beta>0$, let
\begin{equation}\label{eq:area-F}
	F_{\mathrm{area}}(g):=-\bigl(\mathfrak A(g)-\tau\bigr)^2-\beta\,\bigl\|g^{(1)}-(n,n)\bigr\|^2 .
\end{equation}
Since paths start at the origin, $g^{(1)}$ is the final position, so the objective rewards reaching the corner $(n,n)$ while enclosing a signed area close to $\tau$.  This is a Chen representation with $\Y=\X$, $\iota$ the identity, and $d_W=0$ (Assumption~\ref{ass:convergence} holds because every path makes at most $2n$ moves).

\begin{proposition}[Separation from policies on the original states]\label{prop:separation}
	Take $n=2$, $\tau=0$, $\beta=1$.  Let $z_{\mathrm{RU}}$ and $z_{\mathrm{UR}}$ be the augmented states at position $(1,1)$ reached from $(\one,(0,0))$ by the moves $\mathrm R,\mathrm U$ and $\mathrm U,\mathrm R$, respectively.  Then $V(z_{\mathrm{RU}})=V(z_{\mathrm{UR}})=0$, every $\pi\in\Opt(z_{\mathrm{RU}})$ satisfies $\pi(z_{\mathrm{RU}})=\mathrm U$, and every $\pi\in\Opt(z_{\mathrm{UR}})$ satisfies $\pi(z_{\mathrm{UR}})=\mathrm R$.  Consequently, no policy that depends only on the position, or only on the position and level one of $s$, is optimal at both $z_{\mathrm{RU}}$ and $z_{\mathrm{UR}}$.
\end{proposition}
\begin{proof}
	Write $z_{\mathrm{RU}}=(s,(1,1))$.  By \eqref{eq:pl-low} and the area computation \eqref{eq:area}, $s^{(1)}=(1,1)$ and $\mathfrak A(s)=+\tfrac12$. By Lemma~\ref{lem:realizable}, the futures available at $z_{\mathrm{RU}}$ are the paths in $\Paths((1,1))$; up to the final self-loops there are exactly five of them. For each, let $h$ be its signature; the total signature is $s\otimes h$, its level one is $s^{(1)}+h^{(1)}$ by \eqref{eq:product-low}, and its area is computed with \eqref{eq:area-composition}:
	\[
	\mathfrak A(s\otimes h)=\tfrac12+\mathfrak A(h)+\tfrac12\bigl(1\cdot h^{(1)}_2-1\cdot h^{(1)}_1\bigr).
	\]
	\begin{center}
		\small
		\begin{tabular}{lccccc}
			\toprule
			future from $(1,1)$ & $h^{(1)}$ & $\mathfrak A(h)$ & $\mathfrak A(s\otimes h)$ & $\|s^{(1)}+h^{(1)}-(2,2)\|^2$ & $F_{\mathrm{area}}(s\otimes h)$\\
			\midrule
			stop & $(0,0)$ & $0$ & $\tfrac12$ & $2$ & $-\tfrac94$\\
			$\mathrm R$, stop & $(1,0)$ & $0$ & $\tfrac12+0-\tfrac12=0$ & $1$ & $-1$\\
			$\mathrm U$, stop & $(0,1)$ & $0$ & $\tfrac12+0+\tfrac12=1$ & $1$ & $-2$\\
			$\mathrm R,\mathrm U$ & $(1,1)$ & $+\tfrac12$ & $\tfrac12+\tfrac12+0=1$ & $0$ & $-1$\\
			$\mathrm U,\mathrm R$ & $(1,1)$ & $-\tfrac12$ & $\tfrac12-\tfrac12+0=0$ & $0$ & $\phantom{-}0$\\
			\bottomrule
		\end{tabular}
	\end{center}
	Further $\mathrm R$ or $\mathrm U$ actions at the boundary are self-loops and change nothing.  Hence $V(z_{\mathrm{RU}})=0$, attained only by the future ``$\mathrm U,\mathrm R$''; every policy in $\Opt(z_{\mathrm{RU}})$ must therefore take $\mathrm U$ at $z_{\mathrm{RU}}$.  At $z_{\mathrm{UR}}$ we have $\mathfrak A(s)=-\tfrac12$ and the same level one; repeating the computation with $\mathfrak A(s)=-\tfrac12$ gives the values $-\tfrac94,-2,-1,0,-1$ for the five futures, so $V(z_{\mathrm{UR}})=0$ is attained only by ``$\mathrm R,\mathrm U$'', whose first action is $\mathrm R$.  The two augmented states have the same position and the same level one, so a policy depending only on these chooses the same action at both, and is therefore not optimal at one of them.
\end{proof}

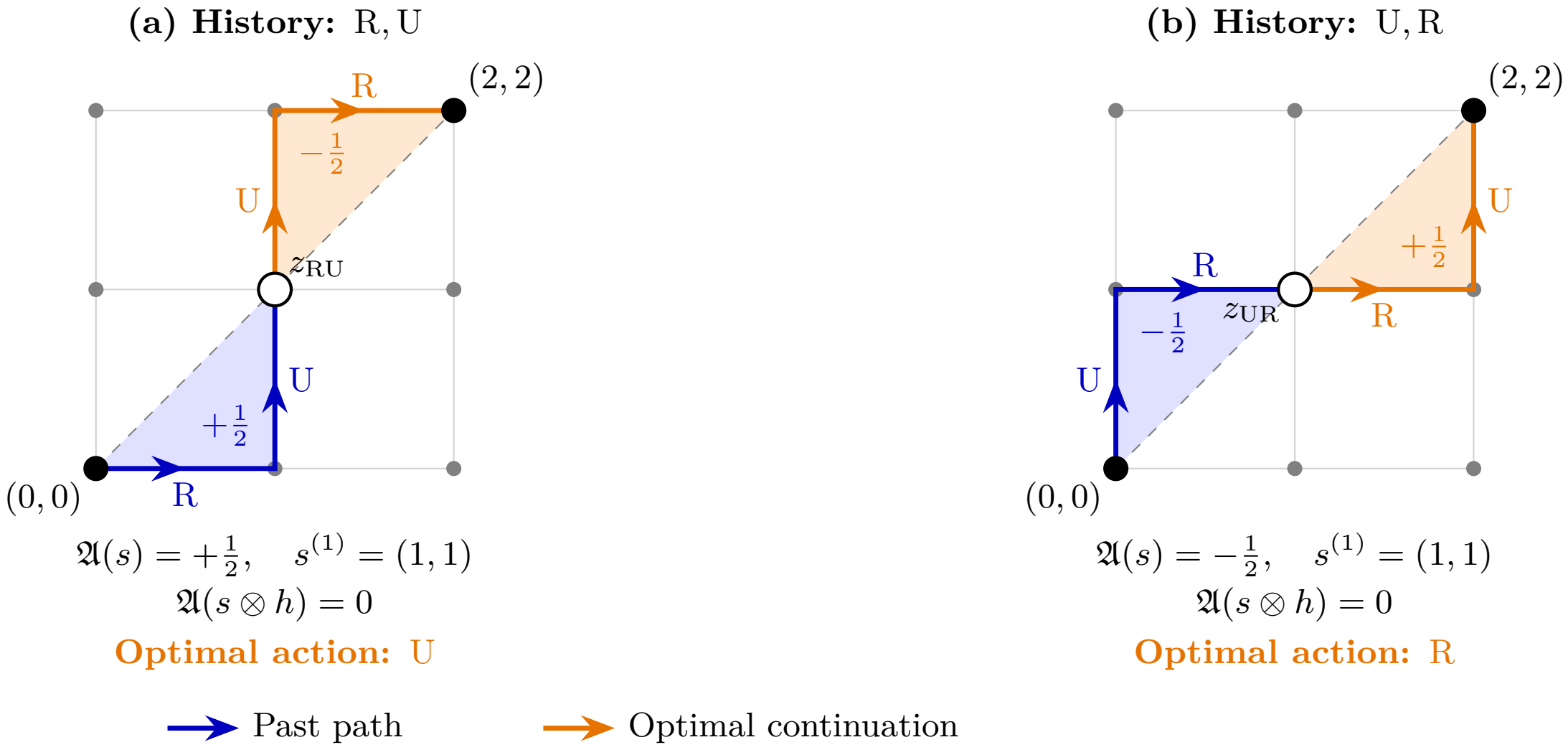
\begin{figure}[t]
	\centering
	\begin{tikzpicture}[
		scale=1.65,
		font=\small,
		past/.style={
			blue!75!black,
			line width=1.3pt,
			postaction={decorate},
			decoration={
				markings,
				mark=at position 0.25 with {\arrow{Stealth}},
				mark=at position 0.75 with {\arrow{Stealth}}
			}
		},
		future/.style={
			orange!90!black,
			line width=1.3pt,
			postaction={decorate},
			decoration={
				markings,
				mark=at position 0.25 with {\arrow{Stealth}},
				mark=at position 0.75 with {\arrow{Stealth}}
			}
		},
		pastlabel/.style={blue!75!black},
		futurelabel/.style={orange!90!black},
		lattice/.style={gray!35, thin},
		diagonal/.style={gray, dashed, thin}
		]
		
		\begin{scope}
			
			\fill[blue!12]
			(0,0) -- (1,0) -- (1,1) -- cycle;
			\fill[orange!18]
			(1,1) -- (1,2) -- (2,2) -- cycle;
			
			\draw[lattice, step=1] (0,0) grid (2,2);
			\draw[diagonal] (0,0) -- (2,2);
			
			\foreach \i in {0,1,2}{
				\foreach \j in {0,1,2}{
					\fill[gray] (\i,\j) circle (1.2pt);
				}
			}
			
			\draw[past]
			(0,0) -- (1,0) -- (1,1);
			\draw[future]
			(1,1) -- (1,2) -- (2,2);
			
			\node[pastlabel, below] at (0.5,0)
			{$\mathrm R$};
			\node[pastlabel, right] at (1,0.5)
			{$\mathrm U$};
			
			\node[futurelabel, left] at (1,1.5)
			{$\mathrm U$};
			\node[futurelabel, above] at (1.5,2)
			{$\mathrm R$};
			
			\node[pastlabel] at (0.73,0.24)
			{$+\frac12$};
			\node[futurelabel] at (1.27,1.76)
			{$-\frac12$};
			
			\fill[black] (0,0) circle (2pt);
			\fill[black] (2,2) circle (2pt);
			\draw[black, thick, fill=white]
			(1,1) circle (2.6pt);
			
			\node[below left] at (0,0) {$(0,0)$};
			\node[above right] at (2,2) {$(2,2)$};
			\node[above right] at (1,1)
			{$z_{\mathrm{RU}}$};
			
			\node[font=\small\bfseries] at (1,2.48)
			{(a) History: $\mathrm R,\mathrm U$};
			
			\node at (1,-0.48)
			{$\mathfrak A(s)=+\frac12,\quad
				s^{(1)}=(1,1)$};
			
			\node at (1,-0.76)
			{$\mathfrak A(s\otimes h)=0$};
			
			\node[futurelabel, font=\small\bfseries]
			at (1,-1.04)
			{Optimal action: $\mathrm U$};
			
		\end{scope}
		
		\begin{scope}[xshift=5.7cm]
			
			\fill[blue!12]
			(0,0) -- (0,1) -- (1,1) -- cycle;
			\fill[orange!18]
			(1,1) -- (2,1) -- (2,2) -- cycle;
			
			\draw[lattice, step=1] (0,0) grid (2,2);
			\draw[diagonal] (0,0) -- (2,2);
			
			\foreach \i in {0,1,2}{
				\foreach \j in {0,1,2}{
					\fill[gray] (\i,\j) circle (1.2pt);
				}
			}
			
			\draw[past]
			(0,0) -- (0,1) -- (1,1);
			\draw[future]
			(1,1) -- (2,1) -- (2,2);
			
			\node[pastlabel, left] at (0,0.5)
			{$\mathrm U$};
			\node[pastlabel, above] at (0.5,1)
			{$\mathrm R$};
			
			\node[futurelabel, below] at (1.5,1)
			{$\mathrm R$};
			\node[futurelabel, right] at (2,1.5)
			{$\mathrm U$};
			
			\node[pastlabel] at (0.27,0.76)
			{$-\frac12$};
			\node[futurelabel] at (1.73,1.24)
			{$+\frac12$};
			
			\fill[black] (0,0) circle (2pt);
			\fill[black] (2,2) circle (2pt);
			\draw[black, thick, fill=white]
			(1,1) circle (2.6pt);
			
			\node[below left] at (0,0) {$(0,0)$};
			\node[above right] at (2,2) {$(2,2)$};
			\node[below left] at (1,1)
			{$z_{\mathrm{UR}}$};
			
			\node[font=\small\bfseries] at (1,2.48)
			{(b) History: $\mathrm U,\mathrm R$};
			
			\node at (1,-0.48)
			{$\mathfrak A(s)=-\frac12,\quad
				s^{(1)}=(1,1)$};
			
			\node at (1,-0.76)
			{$\mathfrak A(s\otimes h)=0$};
			
			\node[futurelabel, font=\small\bfseries]
			at (1,-1.04)
			{Optimal action: $\mathrm R$};
			
		\end{scope}
		
		\begin{scope}[shift={(0.4,-1.45)}]
			
			\draw[blue!75!black, line width=1.3pt,
			-{Stealth}]
			(0,0) -- (0.4,0);
			\node[right] at (0.4,0)
			{Past path};
			
			\draw[orange!90!black, line width=1.3pt,
			-{Stealth}]
			(2.1,0) -- (2.5,0);
			\node[right] at (2.5,0)
			{Optimal continuation};
			
		\end{scope}
		
	\end{tikzpicture}
	\caption{
		Separation from policies on the original states
		for $n=2$, $\tau=0$, and $\beta=1$.
		The two histories reach the same lattice position
		$(1,1)$ and have the same level-one signature,
		but different signed areas.
		The optimal continuations cancel the signed areas
		accumulated along the respective past paths,
		yielding $F_{\mathrm{area}}=0$ in both cases.
		The optimal next action is therefore
		$\mathrm U$ in (a) and $\mathrm R$ in (b).
	}
	\label{fig:area-separation}
\end{figure}

For an illustration, see Figure \ref{fig:area-separation}.  In contrast, in Propositions \ref{prop:terminating} and \ref{prop:discounted} a policy on the original states is optimal from every augmented state.  Although one could also restore a Markov formulation by hand for this particular $F$, i.e., adding the area as a state variable, the Chen framework performs this augmentation uniformly for every $F$ (i.e., $F$ need not be linear or additive) and every level, through the single update rule \eqref{eq:aug-transition}.  The Chen framework also avoids sparse reward because what is updated is not the value but the S-function.  Section \ref{sec:experiments} quantifies the gap of Proposition \ref{prop:separation} for larger grids.

\section{Existence of a uniformly optimal stationary policy}
\label{sec:existence}

The first step towards policy iteration is to show that there is something to converge to: a {\em single} stationary policy on augmented states that is optimal from {\em every} augmented state.  We first show that optimality is preserved along optimal trajectories.

\begin{lemma}[Optimality is inherited along optimal moves]\label{lem:inherit}
	Suppose Assumptions \ref{ass:convergence} and \ref{ass:attainment} hold.  Let $z\in\Z$.
	\begin{enumerate}
		\item For every action $a$, $V(\Tr(z,a))\le V(z)$.
		\item If $\pi\in\Opt(z)$ and $z'=\Tr(z,\pi(z))$, then $V(z')=V(z)$ and $\pi\in\Opt(z')$.
	\end{enumerate}
\end{lemma}
\begin{proof}
	1. If $a$ is a self-loop, $\Tr(z,a)=z$ and there is nothing to prove.  Let $a$ be a move, $z=(s,x)$, and $z_a:=\Tr(z,a)$, whose position $f(x,a)$ differs from $x$.  Take any $\rho\in\Pol$ and define the {\em spliced} policy
	\[
	\eta(w):=\begin{cases}a,& w=z,\\ \rho(w),& w\neq z.\end{cases}
	\]
	$\eta\in\Pol$ because $\Pol$ contains all maps.  From $z$, $\eta$ first takes $a$ and reaches $z_a$.  Afterwards, by Lemma \ref{lem:no-cycle}, the position never returns to $x$, so the augmented state never returns to $z$, and $\eta$ acts exactly like $\rho$.  Hence the path of $\eta$ from $z$ is ``$a$, then the path generated by $\rho$ from $z_a$'', and by Lemma \ref{lem:one-step} (applied to the forced first action),
	\[
	V_\eta(z)=F\bigl(s\otimes e^{f(x,a)-x}\otimes\Sfun^\rho(z_a)\bigr)=V_\rho(z_a).
	\]
	Since $V_\eta(z)\le V(z)$, we get $V_\rho(z_a)\le V(z)$ for every $\rho$, and taking the supremum over $\rho$ gives $V(z_a)\le V(z)$.
	
	2. By Lemma \ref{lem:one-step}, $V(z)=V_\pi(z)=V_\pi(z')\le V(z')$.  By (1) with $a=\pi(z)$, $V(z')\le V(z)$.  Hence $V(z')=V(z)=V_\pi(z')$, i.e., $\pi\in\Opt(z')$.
\end{proof}

\begin{theorem}[Uniformly optimal stationary policy]\label{thm:universal}
	Under Assumptions \ref{ass:convergence} and \ref{ass:attainment}, there exists $\tilde\pi\in\Pol$ such that
	\[
	V_{\tilde\pi}(z)=V(z)\quad\text{and}\quad Q_{\tilde\pi}(z,a)=Q^*(z,a)\qquad\text{for all }z\in\Z,\ a\in\A .
	\]
	No continuity, monotonicity, linearity, or additivity of $F$ is assumed.
\end{theorem}

\begin{proof}[Proof of Theorem \ref{thm:universal}]
	{\em Step 1: consistent selection.} By the well-ordering theorem (equivalent to the axiom of choice), there is a well-order $\prec$ on the set $\Pol$, i.e., a total order in which every nonempty subset has a least element.  For each $z$, $\Opt(z)$ is nonempty by Assumption \ref{ass:attainment}; let $\pi_z$ be its $\prec$-least element.  Define
	\[
	\tilde\pi(z):=\pi_z(z)\qquad(z\in\Z).
	\]
	$\tilde\pi\in\Pol$ because $\Pol$ contains every map $\Z\to\A$.
	
	{\em Step 2: the selected plans can only decrease.} Fix $z_0$ and let $z_{n+1}=\Tr(z_n,\tilde\pi(z_n))$ be the trajectory of $\tilde\pi$.  Since $\tilde\pi(z_n)=\pi_{z_n}(z_n)$, the step from $z_n$ to $z_{n+1}$ is the step taken by the optimal policy $\pi_{z_n}$.  Part 2 of Lemma \ref{lem:inherit} gives
	\[
	V(z_{n+1})=V(z_n)\qquad\text{and}\qquad \pi_{z_n}\in\Opt(z_{n+1}).
	\]
	Since $\pi_{z_{n+1}}$ is the least element of $\Opt(z_{n+1})$ and $\pi_{z_n}$ belongs to this set, $\pi_{z_{n+1}}\preceq\pi_{z_n}$.
	
	{\em Step 3: the selected plans stabilize.} The sequence $\pi_{z_0}\succeq\pi_{z_1}\succeq\pi_{z_2}\succeq\cdots$ is nonincreasing.  In a well-order there is no infinite strictly decreasing sequence (its set of elements would have no least element).  Hence there are $N$ and $\bar\pi\in\Pol$ with $\pi_{z_n}=\bar\pi$ for all $n\ge N$.  Then $\tilde\pi(z_n)=\bar\pi(z_n)$ for all $n\ge N$, so from $z_N$ onward $\tilde\pi$ and $\bar\pi$ generate the same trajectory, and $\Sfun^{\tilde\pi}(z_N)=\Sfun^{\bar\pi}(z_N)$.
	
	{\em Step 4: optimality at $z_0$.} By Lemma \ref{lem:one-step}, the value of $\tilde\pi$ is constant along its own trajectory, so
	\[
	V_{\tilde\pi}(z_0)=V_{\tilde\pi}(z_N)=V_{\bar\pi}(z_N)=V(z_N)=V(z_0),
	\]
	where the third equality holds because $\bar\pi=\pi_{z_N}\in\Opt(z_N)$, and the last one follows from Step 2 by induction.  Since $z_0$ was arbitrary, $V_{\tilde\pi}=V$.
	
	{\em Step 5: action-conditioned values.} By Lemma \ref{lem:one-step} and Step 4, $Q_{\tilde\pi}(z,a)=V_{\tilde\pi}(\Tr(z,a))=V(\Tr(z,a))=Q^*(z,a)$.
\end{proof}

\begin{remark}[Selection argument in the proof of Theorem \ref{thm:universal}]
	If the selections $\pi_z$ are made independently at each $z$, the process fails because $\tilde\pi$ may switch between different optimal plans infinitely often and never execute any of them.  For instance, if every selected plan says ``make one more move and then stop'', the resulting policy moves forever and never stops, and its value can differ from that of every selected plan.  The proof chooses the selections consistently through a well-order, so that along any trajectory the selected plan can change only finitely many times.
\end{remark}

The construction is existential; algorithms are the subject of Sections \ref{sec:improvement} and \ref{sec:stop-aware}.  Note also that different histories can lead to the same augmented state (for example, the collinear paths $0\to1\to2$ and $0\to2$ in $\R$ have the same signature $e^{1}\otimes e^{1}=e^{2}$), so a policy on augmented states necessarily treats such histories alike.  Theorem \ref{thm:universal} shows that this costs nothing; in fact, a selection argument avoids {\em indefinite postponement}.

\begin{remark}[The optimality equation alone does not determine the value]\label{rem:nonunique}
	Lemma \ref{lem:inherit} implies $V(z)=\max_{a}V(\Tr(z,a))$: ``$\le$'' because an optimal policy's first action attains $V(z)$ by part 2 (i.e., for any $\pi\in\Opt(z)$: $V(z)=V(\Tr(z,\pi(z)))\leq\max_{a}V(\Tr(z,a))$), and ``$\ge$'' by part 1.  Equivalently, $Q^*$ is a fixed point of the operator $(TU)(z,a):=\sup_bU(\Tr(z,a),b)$.  However, every constant function is also a fixed point of $T$, so this equation does not characterize $V$; a terminal condition is needed.  In Section \ref{sec:stop-aware}, we see that under the {\em well-foundedness} assumption, the stop-aware equation \eqref{eq:stop-bellman}, which includes the terminal value $F(s)$ of stopping, has $V$ as its unique solution (Proposition \ref{prop:stop-unique}).  Without well-foundedness, uniqueness can fail.  In the additive undiscounted case this is the familiar non-uniqueness in positive dynamic programming \citep{blackwell1967positive}.
\end{remark}

\section{Policy evaluation by the Chen equation}
\label{sec:evaluation}

Policy iteration needs the S-function $\Sfun^\pi$ of the current policy.  In the discounted Bellman case, value iteration for a fixed policy converges from any initial guess, because the operator is a contraction.  The Chen operator is not a contraction (level one is an undiscounted sum).  Nevertheless, it converges when it is started from the identity.

\begin{proposition}[Identity-initialized evaluation]\label{prop:evaluation}
	Fix $\pi\in\Pol$ and a map $\Sfun_0:\Z\to\G$.  Define the iteration
	\begin{equation}\label{eq:eval-iteration}
		\Sfun_{k+1}(z):=e^{x'-x}\otimes\Sfun_k\bigl(\Tr(z,\pi(z))\bigr),\qquad z=(s,x),\ x'=f(x,\pi(z)).
	\end{equation}
	For $z\in\Z$, let $z_0=z,z_1,z_2,\dots$ be the trajectory of $\pi$ from $z$, with positions $x_0,x_1,\dots$, and let $p_k(z):=\Sig(x_0,\dots,x_k)$.  Then for all $k\ge0$,
	\begin{equation}\label{eq:eval-closed}
		\Sfun_k(z)=p_k(z)\otimes\Sfun_0(z_k).
	\end{equation}
	Consequently, under Assumption \ref{ass:convergence}:
	\begin{enumerate}
		\item if $\Sfun_0\equiv\one$, then $\Sfun_k(z)=p_k(z)\to\Sfun^\pi(z)$ for every $z$;
		\item for a general $\Sfun_0$, $\Sfun_k(z)\to\Sfun^\pi(z)$ if and only if $\Sfun_0(z_k)\to\one$;
		\item if the $\pi$-path from $z$ makes at most $D$ moves before taking a self-loop, and $\Sfun_0\equiv\one$, then $\Sfun_k(z)=\Sfun^\pi(z)$ for all $k\ge D$.
	\end{enumerate}
	All statements hold verbatim in the truncated algebra $T^{(M)}(E)$.
\end{proposition}
\begin{proof}
	We prove \eqref{eq:eval-closed} by induction on $k$, simultaneously for all $z$. For $k=0$, $p_0(z)=\one$ and \eqref{eq:eval-closed} reads $\Sfun_0(z)=\Sfun_0(z_0)$.  Assume \eqref{eq:eval-closed} holds for $k$ and all states.  The trajectory of $\pi$ from $z_1=\Tr(z,\pi(z))$ is $z_1,z_2,\dots$, so the induction hypothesis at $z_1$ gives $\Sfun_k(z_1)=\Sig(x_1,\dots,x_{k+1})\otimes\Sfun_0(z_{k+1})$.  Substituting into \eqref{eq:eval-iteration} and using Chen's identity,
	\[
	\Sfun_{k+1}(z)=e^{x_1-x_0}\otimes\Sig(x_1,\dots,x_{k+1})\otimes\Sfun_0(z_{k+1})=\Sig(x_0,\dots,x_{k+1})\otimes\Sfun_0(z_{k+1})=p_{k+1}(z)\otimes\Sfun_0(z_{k+1}).
	\]
	1. With $\Sfun_0\equiv\one$, \eqref{eq:eval-closed} gives $\Sfun_k(z)=p_k(z)$, which converges to $\Sig_\infty((x_n))=\Sfun^\pi(z)$ by Definition \ref{def:infinite-signature} and Assumption \ref{ass:convergence}.
	
	2. By \eqref{eq:eval-closed}, $\Sfun_0(z_k)=p_k(z)^{-1}\otimes\Sfun_k(z)$.  Since $p_k(z)^{-1}\to\Sfun^\pi(z)^{-1}$ by continuity of inversion, $\Sfun_k(z)\to\Sfun^\pi(z)$ implies $\Sfun_0(z_k)\to\Sfun^\pi(z)^{-1}\otimes\Sfun^\pi(z)=\one$; conversely, $\Sfun_0(z_k)\to\one$ implies $\Sfun_k(z)=p_k(z)\otimes\Sfun_0(z_k)\to\Sfun^\pi(z)$.
	
	3. After the last move, every further increment is $e^0=\one$, so $p_k(z)=p_D(z)=\Sfun^\pi(z)$ for all $k\ge D$.
	
	The truncated statements follow from part 1 of Lemma \ref{lem:truncation}, since $\proj_{\le M}$ preserves products and the identity, and hence inverses, while its continuity ensures that it also preserves limits.
\end{proof}

The identity $\one$ plays the role of the value $0$ in undiscounted value iteration, where an incorrect initial value at the end of the horizon is never forgotten; part 2 shows that a wrong initialization biases the result by exactly the factor $\lim_k\Sfun_0(z_k)$.
We note that, once $\Sfun^\pi$ is computed, $V_\pi(z)=F(s\otimes\Sfun^\pi(z))$ for every $F$ simultaneously.

\section{Policy improvement}
\label{sec:improvement}

\subsection{Naive greedy improvement can fail}

The direct transcription of Howard's improvement step is the \emph{greedy} update
\begin{equation}\label{eq:greedy}
	\mu(z)\in\argmax_{a\in\A}Q_\pi(z,a)\qquad(z\in\Z),
\end{equation}
which, by \eqref{eq:Q-equals-V}, picks the action whose successor has the largest value under the old policy. In the additive discounted case, $V_\mu\ge V_\pi$.  The usual proof unrolls the inequality $\max_aQ_\pi(z,a)\ge V_\pi(z)$ along the trajectory of $\mu$ for $N$ steps and then lets $N\to\infty$, discarding the remaining value with the factor $\gamma^N\to0$.  Without discounting, the remainder need not vanish, and improvement can fail.

\begin{example}[Greedy deterioration]\label{ex:greedy-failure}
	Let $E=\R^2$ and $u_n:=1-2^{-n}$ ($u_0=0$, $u_n\uparrow1$).  Define the positions
	\[
	b_n=(u_n,0),\quad t_n=(u_n,1+u_n),\quad b_\infty=(1,0),\quad t_\infty=(1,2),\quad c=(0,-1),\quad t=(0,3),
	\]
	and the actions $\A=\{\mathrm R,\mathrm G,\mathrm A\}$:
	\begin{itemize}
		\item at $b_n$: $\mathrm R$ moves to $b_{n+1}$ (``right''), $\mathrm G$ moves to $t_n$ (``go up''), $\mathrm A$ moves to $c$ (``alternative'');
		\item at $b_\infty$: $\mathrm R$ is a self-loop, $\mathrm G$ moves to $t_\infty$, $\mathrm A$ moves to $c$;
		\item at $c$: $\mathrm G$ moves to $t$; $\mathrm R$ and $\mathrm A$ are self-loops;
		\item all $t$-states are absorbing (every action is a self-loop).
	\end{itemize}
	Every path has finite length: it consists of a (possibly infinite) part of the chain $b_0\to b_1\to\cdots$, of length at most $1$, followed by at most two further steps. Hence Assumption~\ref{ass:convergence} holds by Lemma \ref{lem:finite-length}.  Let
	\[
	F(g):=\sigma\bigl(g^{(1)}_2\bigr),\qquad \sigma(v):=\frac{1}{1+\exp(-v)},
	\]
	a bounded, continuous, increasing function of the total vertical displacement (denoted by $v$ which corresponds to the second coordinate of the level one signature).  From any $b$-state, the best one can do is $\mathrm A$ then $\mathrm G$, with vertical displacement $-1+4=3$, so Assumption \ref{ass:attainment} also holds.
	
	Let $\pi$ take $\mathrm G$ at every $b$-state and stay at $c$.  Consider $z=(s,b_n)$ and write $v:=s^{(1)}_2$ for the vertical displacement so far.  Using that $F$ depends only on the vertical component of level one, which is additive \eqref{eq:pl-low}:
	\begin{itemize}
		\item $Q_\pi(z,\mathrm R)$: move to $b_{n+1}$ (vertical change $0$), then $\pi$ takes $\mathrm G$ to $t_{n+1}$ (vertical change $1+u_{n+1}$); value $\sigma(v+1+u_{n+1})$;
		\item $Q_\pi(z,\mathrm G)$: vertical change $1+u_n$; value $\sigma(v+1+u_n)$;
		\item $Q_\pi(z,\mathrm A)$: move to $c$ (vertical change $-1$), then $\pi$ stays; value $\sigma(v-1)$.
	\end{itemize}
	Since $u_{n+1}>u_n$ and $\sigma$ is strictly increasing, $\mathrm R$ is the {\em unique} greedy action at every $b_n$, regardless of tie-breaking.  The greedy policy $\mu$ therefore moves $b_0\to b_1\to b_2\to\cdots$ forever. The vertical displacement of this path is $0$, so from $z_0=(\one,b_0)$,
	\[
	V_\mu(z_0)=\sigma(0)=0.5\;<\;V_\pi(z_0)=\sigma(1+u_0)=\sigma(1)\approx0.731 .
	\]
	In terms of action-conditioned values at $z_0$ with the first action $\mathrm R$ (which leads to $z_1=(e^{b_1-b_0},b_1)$, still with $v=0$):
	\begin{align*}
		Q_\mu(z_0,\mathrm R)&=V_\mu(z_1)=\sigma(0)=0.5,\\
		Q_\pi(z_0,\mathrm R)&=V_\pi(z_1)=\sigma(1+u_1)=\sigma(1.5)\approx0.818,\\
		(TQ_\pi)(z_0,\mathrm R)&=\max_bQ_\pi(z_1,b)=Q_\pi(z_1,\mathrm R)=\sigma(1+u_2)=\sigma(1.75)\approx0.852,
	\end{align*}
	so $Q_\mu(z_0,\mathrm R)<Q_\pi(z_0,\mathrm R)<(TQ_\pi)(z_0,\mathrm R)$.
	Here, 
	\[
	(TQ)(z,a):=\max_{b\in\mathcal A}Q(\Tr(z,a),b).
	\]
	So the greedy policy is strictly worse than the current one, both in $V$ and in $Q$.
\end{example}

At every step, $\mu$ postpones the action $\mathrm G$ that the current policy would take one step later, and the postponement is repeated forever.  This is the same mechanism as in undiscounted total-reward problems \citep{strauch1966negative}.  This performance difference is clarified below.

\subsection{A finite-prefix performance-difference identity}

Define the {\em Chen advantage} of $a$ at $z$ with respect to $\pi$:
\[
\mathrm{Adv}_\pi(z,a):=Q_\pi(z,a)-V_\pi(z)\overset{\eqref{eq:Q-equals-V}}{=}V_\pi(\Tr(z,a))-V_\pi(z).
\]

\begin{proposition}[Performance difference]\label{prop:perf-diff}
	Let $\pi,\mu\in\Pol$, $z_0\in\Z$, and let $z_{n+1}=\Tr(z_n,\mu(z_n))$ be the trajectory of $\mu$.  For every $N\ge1$,
	\begin{equation}\label{eq:perf-diff}
		V_\mu(z_0)-V_\pi(z_0)=\underbrace{\sum_{n=0}^{N-1}\mathrm{Adv}_\pi\bigl(z_n,\mu(z_n)\bigr)}_{\text{accumulated advantages}}+\underbrace{\bigl[V_\mu(z_0)-V_\pi(z_N)\bigr]}_{\text{terminal correction}}.
	\end{equation}
	Define $B_N:=V_\pi(z_N)$, i.e., the
	value under $\pi$ of the augmented state reached after $N$
	steps along the trajectory generated by $\mu$.
	If $\mu$ is greedy in the sense of \eqref{eq:greedy}, every term of the sum is nonnegative, and $B_N$ is nondecreasing in $N$.
\end{proposition}
\begin{proof}
	Since $z_{n+1}=\Tr(z_n,\mu(z_n))$, the definition of the advantage gives $\mathrm{Adv}_\pi(z_n,\mu(z_n))=V_\pi(z_{n+1})-V_\pi(z_n)$.  The sum telescopes:
	\[
	\sum_{n=0}^{N-1}\bigl(V_\pi(z_{n+1})-V_\pi(z_n)\bigr)=V_\pi(z_N)-V_\pi(z_0).
	\]
	Adding $V_\mu(z_0)-V_\pi(z_N)$ to both sides gives \eqref{eq:perf-diff}.  If $\mu$ is greedy, then by \eqref{eq:greedy}, it follows that $Q_\pi(z_n,\mu(z_n))\ge Q_\pi(z_n,\pi(z_n))=V_\pi(z_n)$, i.e., $\mathrm{Adv}_\pi(z_n,\mu(z_n))\ge0$; consequently, $B_{n+1}\ge B_n$.
\end{proof}

The identity uses no additivity of $F$.  The quantity $B_N=V_\pi(z_N)$ is the value of the ``hybrid'' that follows $\mu$ for $N$ steps and then reverts to $\pi$; explicitly,
\[
B_N=F\bigl(s_0\otimes p_N\otimes\Sfun^\pi(z_N)\bigr),\qquad V_\mu(z_0)=F\bigl(s_0\otimes\Sfun^\mu(z_0)\bigr),
\]
where $p_N$ is the signature of the first $N$ steps of $\mu$.  The terminal correction compares the new policy with these hybrids.  The convergence of the signatures of $\mu$ and $\pi$ separately does not make it vanish, because $\Sfun^\pi(z_N)$ need not approach $\one$.  In Example \ref{ex:greedy-failure}, $B_N=\sigma(1+u_N)\to\sigma(2)$ while $V_\mu(z_0)=\sigma(0)$, so the accumulated advantages converge to $\sigma(2)-\sigma(1)>0$ and the terminal correction to $\sigma(0)-\sigma(2)<0$ (see Figure \ref{fig:exp3} in Section \ref{sec:experiments}).

\subsection{When greedy improvement holds}

\begin{theorem}[Characterization of greedy improvement]\label{thm:greedy-equivalence}
	Suppose Assumption \ref{ass:convergence} holds, and let $\mu$ be greedy for $\pi$. For each $z_0$, the limit $B_\infty(z_0):=\lim_{N\to\infty}V_\pi(z_N)\in(-\infty,\infty]$ along the $\mu$-trajectory exists. The following are equivalent:
	\begin{enumerate}\renewcommand{\labelenumi}{(\roman{enumi})}
		\item (one-sided tail condition) $B_\infty(z_0)\le V_\mu(z_0)$ for every $z_0$;
		\item $V_\mu(z)\ge\max_aQ_\pi(z,a)$ for every $z$.
	\end{enumerate}
	Under either condition, $Q_\mu\ge TQ_\pi\ge Q_\pi$ and $V_\mu\ge V_\pi$ pointwise.
\end{theorem}
\begin{proof}
	The limit exists because $(B_N)$ is nondecreasing (Proposition \ref{prop:perf-diff}).
	
	(i)$\Rightarrow$(ii): For any $z_0$, monotonicity gives $B_\infty(z_0)\ge B_1=V_\pi(z_1)=Q_\pi(z_0,\mu(z_0))=\max_aQ_\pi(z_0,a)$, using \eqref{eq:Q-equals-V} and greediness.  Combining with (i), $V_\mu(z_0)\ge\max_aQ_\pi(z_0,a)$.
	
	(ii)$\Rightarrow$(i): Along the $\mu$-trajectory, $V_\mu(z_N)=V_\mu(z_0)$ by Lemma \ref{lem:one-step}.  For every $N$,
	\[
	B_N=V_\pi(z_N)=Q_\pi\bigl(z_N,\pi(z_N)\bigr)\le\max_aQ_\pi(z_N,a)\overset{\text{(ii)}}{\le}V_\mu(z_N)=V_\mu(z_0).
	\]
	Letting $N\to\infty$ gives (i).
	
	Consequences: from (ii) and $\max_aQ_\pi(z,a)\ge Q_\pi(z,\pi(z))=V_\pi(z)$ we get $V_\mu\ge V_\pi$.  Applying (ii) at $\Tr(z,a)$ and using \eqref{eq:Q-equals-V},
	\begin{align*}
		Q_\mu(z,a)=V_\mu(\Tr(z,a))&\ge\max_bQ_\pi(\Tr(z,a),b)=(TQ_\pi)(z,a)\\
		&\ge Q_\pi\bigl(\Tr(z,a),\pi(\Tr(z,a))\bigr)=V_\pi(\Tr(z,a))=Q_\pi(z,a).\qedhere
	\end{align*}
\end{proof}

Theorem \ref{thm:greedy-equivalence} is a characterization rather than a new sufficient condition: (i) is (ii) seen along trajectories. The following verifiable sufficient condition is what is useful in practice.

\begin{proposition}[Vanishing old-policy tails]\label{prop:tail-sufficient}
	Under Assumption \ref{ass:convergence}, let $\mu$ be greedy for $\pi$, fix $z_0=(s_0,x_0)$, and along the $\mu$-trajectory let $r_N:=\Sfun^\pi(z_N)$.  If $r_{N_j}\to\one$ along some subsequence $N_j\to\infty$, and $F$ is upper semicontinuous at $s_0\otimes\Sfun^\mu(z_0)$, then condition (i) of Theorem \ref{thm:greedy-equivalence} holds at $z_0$.
\end{proposition}
\begin{proof}
	Let $p_N$ be the signature of the first $N$ steps of $\mu$ from $z_0$, so that $s_N=s_0\otimes p_N$ and $B_N=F(s_0\otimes p_N\otimes r_N)$.  By Assumption \ref{ass:convergence}, $p_N\to\Sfun^\mu(z_0)$.  By continuity of the product, $s_0\otimes p_{N_j}\otimes r_{N_j}\to s_0\otimes\Sfun^\mu(z_0)\otimes\one=s_0\otimes\Sfun^\mu(z_0)$.  Upper semicontinuity of $F$ at this point gives
	\[
	\limsup_{j\to\infty}B_{N_j}\le F\bigl(s_0\otimes\Sfun^\mu(z_0)\bigr)=V_\mu(z_0).
	\]
	Since $(B_N)$ is nondecreasing, $B_\infty(z_0)=\lim_jB_{N_j}$, and (i) follows.
\end{proof}

\begin{corollary}[Discounted MDPs: Howard's policy iteration]\label{cor:howard-discounted}
	In the representation of Proposition \ref{prop:discounted}, every greedy pair $(\pi,\mu)$ satisfies the hypotheses of Proposition \ref{prop:tail-sufficient} at every $z_0$, so greedy improvement holds.  If $\pi$ is lifted from a policy $\bar\pi$ on $\Y$ (i.e., $\pi(s,(\iota(y,n),w))=\bar\pi(y)$) and ties are broken by a rule that depends on $y$ only, the greedy policy $\mu$ is lifted from Howard's update
	\[
	\bar\mu(y)\in\argmax_{a\in\A}\bigl\{r(y,a)+\gamma\,v^{\bar\pi}_\gamma(g(y,a))\bigr\}.
	\]
	Hence Chen policy iteration reproduces the iterates of Howard's policy iteration, and in particular terminates after finitely many iterations at an optimal policy.
\end{corollary}
\begin{proof}
	{\em Tail condition.} Let $K:=2\max_y\|\iota_0(y)\|+1+\max_{y,a}|r(y,a)|$.  As shown in Appendix \ref{app:proofs-representation}, a step taken at clock value $\gamma^m$ has length at most $K\gamma^m$.  If $z_N$ has clock $\gamma^{m}$, every subsequent path therefore has length at most $\sum_{j\ge0}K\gamma^{m+j}=K\gamma^m/(1-\gamma)$, and by Lemma~\ref{lem:finite-length} $\|r_N^{(k)}\|\le\bigl(K\gamma^m/(1-\gamma)\bigr)^k/k!$.  Along any trajectory the clock exponent $m$ increases by one at every step, so $r_N\to\one$ at every level. $F$ is linear, hence continuous.
	
	{\em Greedy actions.} Let $z=(s,x)$ with $x=(\iota(y,n),w)$.  For the lifted $\pi$, the future path from $z$ has level-one $w$-component $\sum_{j\ge0}\gamma^{n+j}r(y_j,\bar\pi(y_j))=\gamma^nv^{\bar\pi}_\gamma(y)$, so by \eqref{eq:product-low}
	\[
	V_\pi(z)=\langle e_w,s^{(1)}\rangle+\gamma^n v^{\bar\pi}_\gamma(y).
	\]
	Taking $a$ adds $\gamma^nr(y,a)$ to $w$ and moves to $(g(y,a),n+1)$, so by \eqref{eq:Q-equals-V}
	\[
	Q_\pi(z,a)=V_\pi(\Tr(z,a))=\langle e_w,s^{(1)}\rangle+\gamma^n r(y,a)+\gamma^{n+1}v^{\bar\pi}_\gamma(g(y,a))=\langle e_w,s^{(1)}\rangle+\gamma^n\bigl\{r(y,a)+\gamma v^{\bar\pi}_\gamma(g(y,a))\bigr\}.
	\]
	The first term does not depend on $a$ and $\gamma^n>0$, so the maximizers over $a$ are exactly Howard's maximizers at $y$.  The same computation shows that the lifted policy's value determines Howard's value, so the two sequences of iterates coincide; Howard's policy iteration terminates after finitely many iterations at an optimal policy \citep{puterman1994markov}.
\end{proof}

\subsection{Safe improvement by finitely many changes}

To handle the option of stopping explicitly, define the {\em stop-aware score}
\begin{equation}\label{eq:stop-score}
	H_\pi(z,a):=\begin{cases}F(s), & f(x,a)=x\quad\text{(self-loop: stop forever)},\\ V_\pi(\Tr(z,a)), & f(x,a)\ne x\quad\text{(move once, then follow $\pi$)},\end{cases}\qquad z=(s,x).
\end{equation}
For a self-loop, $H_\pi$ is the value of stopping {\em forever}, not the value of pausing once and then following $\pi$ (which would equal $V_\pi(z)$, since $\Tr(z,a)=z$).  The action selected by the current policy provides a baseline for evaluating other actions:

\begin{lemma}[Score of the current policy]\label{lem:incumbent}
	For every $\pi$ and $z$, $H_\pi(z,\pi(z))=V_\pi(z)$.
\end{lemma}
\begin{proof}
	If $\pi(z)$ is a self-loop, $\pi$ stays at $z$ forever (see Section \ref{sec:assumptions}), so $\Sfun^\pi(z)=\one$ and $V_\pi(z)=F(s)=H_\pi(z,\pi(z))$.  If $\pi(z)$ is a move, $H_\pi(z,\pi(z))=V_\pi(\Tr(z,\pi(z)))=V_\pi(z)$ by \eqref{eq:Q-equals-V}.
\end{proof}

\begin{theorem}[Finite-support improvement]\label{thm:finite-support}
	Suppose Assumption \ref{ass:convergence} holds.  Let $\pi\in\Pol$ and let $K\subset\Z$ be a finite set of augmented states.  For each $z\in K$, choose an action $a_z$ with
	\[
	H_\pi(z,a_z)\ge V_\pi(z),
	\]
	and define $\mu(z):=a_z$ for $z\in K$ and $\mu(z):=\pi(z)$ for $z\notin K$.  Then for all $z\in\Z$ and $a\in\A$,
	\[
	V_\mu(z)\ge H_\pi\bigl(z,\mu(z)\bigr)\ge V_\pi(z)\qquad\text{and}\qquad Q_\mu(z,a)\ge Q_\pi(z,a).
	\]
	If $H_\pi(z,a_z)>V_\pi(z)$, the improvement at $z$ is strict.
\end{theorem}

The proof (Appendix \ref{app:proofs-improvement}) uses Lemma \ref{lem:no-cycle}: along a $\mu$-trajectory, each state of $K$ is visited at most once before a self-loop, so after the last visit to $K$ the trajectory either follows $\pi$ or has stopped.  No tail condition and no regularity of $F$ is needed.  The price is that finite changes may never reach an optimum that requires infinitely many coordinated changes:

\begin{example}[An optimum not reachable by finite changes]\label{ex:inaccessible}
	Let $b_n=(u_n,0)$ and $b_\infty=(1,0)$ as before, with two actions.  At $b_n$, $\mathrm R$ moves to $b_{n+1}$ and $\mathrm E$ moves to the absorbing state $(u_n,-1)$; at $b_\infty$, $\mathrm R$ is a self-loop and $\mathrm E$ moves to $(1,-1)$.  Let $F(g)=\sigma(g^{(1)}_2)$, and let $\pi$ take $\mathrm E$ everywhere.  From $(\one,b_0)$, $\pi$ obtains $\sigma(-1)$.  For any modification $\mu$ of $\pi$ on a finite set $K$, the path from $(\one,b_0)$ visits $K$ at most $|K|$ times, so after finitely many $\mathrm R$ moves it takes $\mathrm E$ and obtains $\sigma(-1)$ again. Taking $\mathrm R$ forever, however, gives vertical displacement $0$ and value $\sigma(0)>\sigma(-1)$.
\end{example}

\section{Stop-aware policy iteration}
\label{sec:stop-aware}

Simultaneous updates at all states become safe when no path can move infinitely often.

\begin{assumption}[Well-founded moves]\label{ass:wf}
	There is no infinite sequence $x_0,x_1,\dots$ in $\X$ with $x_{n+1}=f(x_n,a_n)\neq x_n$ for all $n$.
\end{assumption}

Assumption \ref{ass:wf} implies Assumption \ref{ass:convergence}: every path makes finitely many moves and then stays at a self-loop, so every S-function is a finite Chen product.  The sets $\X$ and $\A$ may be infinite. Define the {\em height} $h(x)\in\N\cup\{\infty\}$ of a position as the supremum of the number of moves over all paths from $x$; a move $x\to x'$ satisfies $h(x')\le h(x)-1$ whenever $h(x)<\infty$.

\begin{proposition}[Stop-aware optimality equation]\label{prop:stop-unique}
	Under Assumptions \ref{ass:attainment} and \ref{ass:wf}, $V$ satisfies, for $z=(s,x)$,
	\begin{equation}\label{eq:stop-bellman}
		V(z)=\max_{a\in\A}\begin{cases}F(s), & f(x,a)=x,\\ V(\Tr(z,a)), & f(x,a)\neq x,\end{cases}
	\end{equation}
	with the maximum attained.  If the maxima in \eqref{eq:stop-bellman} exist for every real-valued function in place of $V$ (for instance, if $\A$ is finite), then $V$ is the unique real-valued solution of \eqref{eq:stop-bellman}.
\end{proposition}

\begin{remark}[Without well-foundedness]\label{rem:spurious}
	Uniqueness fails without Assumption \ref{ass:wf}; \eqref{eq:stop-bellman} need not have a unique solution.  To see this, consider Example \ref{ex:inaccessible}, where the optimal value function is $V(s,b_n)=\sigma(s_2^{(1)})$, which satisfies \eqref{eq:stop-bellman}.  Define another function $U$ by $U(s,b_n):=\sigma(s^{(1)}_2+5)$ for all $s$ and $n<\infty$, and $U=V$ at all other augmented states.  At $(s,b_n)$ with $n<\infty$, both actions are moves; $\mathrm R$ does not change $s^{(1)}_2$ and leads to $U=\sigma(s^{(1)}_2+5)$, while $\mathrm E$ leads to an absorbing state with $U=V=\sigma(s^{(1)}_2-1)$.  Hence the right-hand side of \eqref{eq:stop-bellman} at $(s,b_n)$ equals $\sigma(s^{(1)}_2+5)=U(s,b_n)$.  At the other states $U=V$, and no successor belongs to the states where they differ, so \eqref{eq:stop-bellman} holds there as well.  Thus $U$ solves \eqref{eq:stop-bellman}, but $U\neq V$.
\end{remark}

We now give the Chen-equation based stop-aware policy iteration in Algorithm \ref{alg:stop-aware-pi}.

\begin{algorithm}[t]
	\caption{Chen-equation based stop-aware policy iteration}
	\label{alg:stop-aware-pi}
	\begin{algorithmic}[1]
		\Require Initial policy $\pi_0\in\Pi$; fixed action selection rule
		\For{$k=0,1,2,\ldots$}
		\State \textbf{Evaluation:}
		Compute $S^{\pi_k}$ (e.g., by Proposition \ref{prop:evaluation})
		and $V_{\pi_k}(z)=F(s\otimes\Sfun^{\pi_k}(z))$,
		where $z=(s,x)$.
		\State \textbf{Improvement:}
		For each $z\in\mathcal Z$, let
		\[
		\mathcal M_k(z)
		:=\argmax_{a\in\mathcal A}H_{\pi_k}(z,a),
		\]
		where $H_{\pi_k}$ is defined in
		\eqref{eq:stop-score}.
		\If{$\pi_k(z)\in\mathcal M_k(z)$}
		\State $\pi_{k+1}(z)\gets\pi_k(z)$
		\Else
		\State Choose $\pi_{k+1}(z)\in\mathcal M_k(z)$
		using a fixed selection rule.
		\EndIf
		\EndFor
	\end{algorithmic}
\end{algorithm}

\begin{theorem}[Monotone improvement]\label{thm:wf-monotone}
	Suppose Assumption \ref{ass:wf} holds and the maximizers in Algorithm \ref{alg:stop-aware-pi} exist.  Then Algorithm \ref{alg:stop-aware-pi} enjoys the following: for every $\pi_0$, every $k$, and every $z$,
	\[
	V_{\pi_{k+1}}(z)\ge\max_aH_{\pi_k}(z,a)\ge V_{\pi_k}(z),\qquad\text{and}\qquad Q_{\pi_{k+1}}\ge Q_{\pi_k}.
	\]
\end{theorem}

\begin{theorem}[Finite-iteration optimality at each state]\label{thm:wf-pointwise}
	In addition to the assumptions of Theorem \ref{thm:wf-monotone}, suppose Assumption \ref{ass:attainment} also holds.  For each $z\in\Z$, let $m(z)$ be the minimum number of moves among all optimal paths starting from $z$.  Then the policies generated by Algorithm \ref{alg:stop-aware-pi} satisfy $V_{\pi_k}(z)=V(z)$ for all $k\ge m(z)+1$.  Moreover, once $V_{\pi_k}(z)=V(z)$, the action $\pi_k(z)$ remains unchanged in all subsequent iterations.
\end{theorem}

\begin{corollary}[Bounded height]\label{cor:bounded-height}
	Suppose $\A$ is finite and there exists $D<\infty$ such that $h(x)\le D$ for every $x\in\X$.  Then Assumptions \ref{ass:wf} and \ref{ass:attainment} hold, and Algorithm \ref{alg:stop-aware-pi} satisfies $V_{\pi_D}=V$ and $Q_{\pi_D}=Q^*$ for every initial policy $\pi_0\in\Pi$.
\end{corollary}

The proofs are in Appendix \ref{app:proofs-stop}.  The idea is backward induction run ``inside'' policy iteration.  After one iteration, the policy becomes optimal at states where stopping is optimal.  Each subsequent iteration extends optimality to states that are one additional move away along an optimal path.  Consequently, the bound $D$ in Corollary \ref{cor:bounded-height} does not depend on the size of $\X$, on $F$, or on the initial policy.

\begin{remark}[Why the stop score matters]\label{rem:stopscorematters}
Let $\X=\{0,1\}\subset\R$, with a self-loop $\mathrm W$ (``wait'') at $0$ and a move $\mathrm G:0\to1$; $1$ is absorbing. Take $F(g)=\exp(-\|g^{(1)}\|^2)$ and the current policy $\pi$ that takes $\mathrm G$.  At $(\one,0)$, pausing once with $\mathrm W$ leads back to $(\one,0)$, after which $\pi$ takes $\mathrm G$; hence $Q_\pi((\one,0),\mathrm W)=Q_\pi((\one,0),\mathrm G)=F(e^{1})=\exp(-1)$.  Under ordinary greedy improvement with a tie-breaking rule that retains the current action, the policy therefore remains unchanged (i.e., it keeps $\mathrm G$) and never discovers that stopping forever gives $F(\one)=1$.  In contrast, the stop-aware score is $H_\pi((\one,0),\mathrm W)=F(\one)=1>\exp(-1)=H_\pi((\one,0),\mathrm G)$, and one iteration switches to $\mathrm W$.
\end{remark}

\begin{proposition}[Terminating MDPs: Howard's policy iteration]\label{prop:stop-aware-howard}
	In the representation of Proposition \ref{prop:terminating}, Corollary \ref{cor:bounded-height} applies with $D=|\Y\setminus\mathcal T|$.  If $\pi_0$ is lifted from a policy on $\Y$ and ties are broken by a rule that depends on $y$ only, stop-aware Chen policy iteration reproduces the iterates of Howard's policy iteration.
\end{proposition}
\begin{proof}
	{\em Moves and self-loops.} At a non-terminal $y$, every action changes $y$: if $g(y,a)=y$, repeating $a$ would never reach $\mathcal T$. Hence every action at a non-terminal position is a move.  At a terminal $y$, $g(y,a)=y$ and $r(y,a)=0$, so every action is a self-loop of the position $(\iota(y),w)$.
	
	{\em Scores.} For a lifted $\pi$ (from $\bar\pi$) and $z=(s,(\iota(y),w))$, level one of the future path has $w$-component $v^{\bar\pi}(y)$ (the total reward of $\bar\pi$ from $y$), so $V_\pi(z)=\langle e_w,s^{(1)}\rangle+v^{\bar\pi}(y)$.  At a non-terminal $y$, all actions are moves and
	\[
	H_\pi(z,a)=V_\pi(\Tr(z,a))=\langle e_w,s^{(1)}\rangle+r(y,a)+v^{\bar\pi}(g(y,a)),
	\]
	whose maximizers over $a$ are Howard's.  At a terminal $y$, all actions are self-loops with $H_\pi(z,a)=F(s)=\langle e_w,s^{(1)}\rangle=V_\pi(z)$, so the current action is kept.
	
	{\em Height.} Every path visits each non-terminal state at most once (Proposition \ref{prop:terminating}), so it makes at most $D$ moves.
\end{proof}

%% file: numerical.tex
\section{Numerical examples}
\label{sec:experiments}

In this section, we give numerical examples that reflect the theory introduced in this paper.  All signatures are computed with the truncated Chen product; by Lemma \ref{lem:truncation}, truncation at the highest level on which $F$ depends introduces no error.  Details are given in Appendix \ref{app:experiments}.

\subsection{Experiment 1: Deterministic MDPs (Propositions \ref{prop:terminating} and \ref{prop:discounted}, Corollary \ref{cor:howard-discounted}, Proposition \ref{prop:stop-aware-howard})}

\begin{figure}[t]
	\centering
	\includegraphics[width=0.9\linewidth]{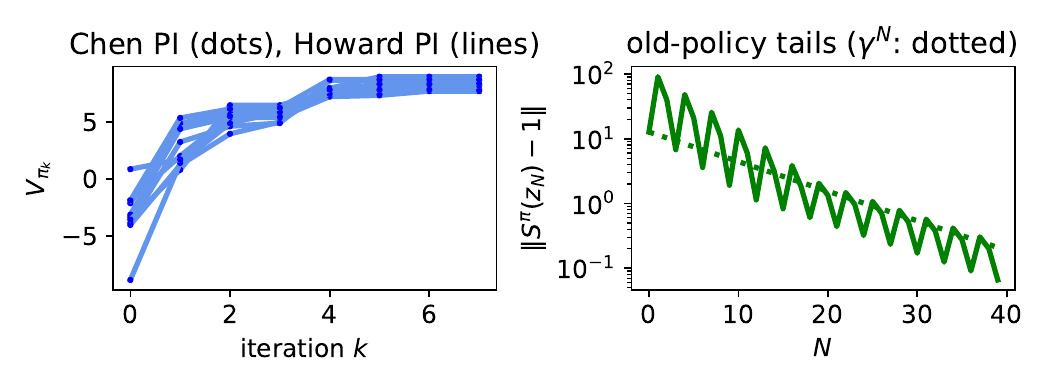}
	\caption{Experiment 1.  Left: values $V_{\pi_k}(y)$ of Chen policy iteration (dots) and Howard's policy iteration (lines) for a discounted MDP (every third state shown); they coincide.  Right: distance of old-policy tail signatures from $\one$ along the trajectory, compared with the order of $\gamma^N$.}
	\label{fig:exp1}
\end{figure}

We generated 10 random deterministic discounted MDPs ($|\Y|=30$, $|\A|=4$, $\gamma=0.9$, rewards uniform on $[-1,1]$).  We ran Chen policy iteration, in which policy evaluation is the identity-initialized Chen recursion (Proposition \ref{prop:evaluation}) on the time-augmented representation of Proposition \ref{prop:discounted} with signatures truncated at level $2$.  We compared it with Howard's policy iteration from the same initial policy.  For signature evaluation, we used a forward rollout of $H=300$ steps, which is mathematically equivalent to $H$ iterations of the identity-initialized Chen recursion.  The two methods produced the same sequence of value functions in every instance, up to negligible numerical differences (Figure \ref{fig:exp1}, left), and required the same number of policy evaluations (4 to 8).  The old-policy tails $\Sfun^\pi(z_N)$ approach $\one$, consistent with the theoretical decay rate of $O(\gamma^N)$ (Figure \ref{fig:exp1}, right), as used in Corollary \ref{cor:howard-discounted}.  On 20 random terminating MDPs on acyclic graphs ($|\Y|=40$, $|\A|=3$), stop-aware Chen policy iteration again produced the same sequence of value functions as Howard's
policy iteration (maximum absolute difference $5.3\times10^{-15}$).  It required 3 to 6 policy evaluations, and the number of policy updates never exceeded the maximal height $D:=\max_{x}h(x)$ of the instance, which ranged from $D\in[24,31]$.  This is the bound of Corollary \ref{cor:bounded-height}.

\subsection{Experiment 2: Beyond MDPs (Proposition \ref{prop:separation}, Corollary \ref{cor:bounded-height}).}
\begin{figure}[t]
	\centering
	\includegraphics[width=0.9\linewidth]{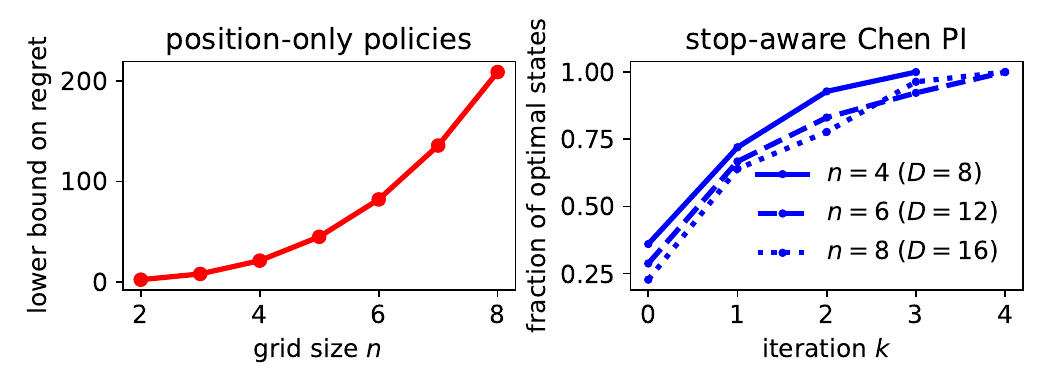}
	\caption{Experiment 2.  Left: lower bound on the worst-case regret of position-only policies as a function of the lattice size $n$.  Right: fraction of reachable augmented states at which the optimal value is attained after each iteration of stop-aware Chen policy iteration, starting from the policy that stops immediately.  The theoretical upper bound on the number of policy updates is $D=2n$ (Corollary \ref{cor:bounded-height}).}
	\label{fig:exp2}
\end{figure}

We use the lattice problem \eqref{eq:area-F} with $\tau=0$ and $\beta=1$ on $\{0,\dots,n\}^2$.  Since $F$ depends only on signature levels up to $2$,
we can work exactly in the truncated algebra of level $2$
by Lemma \ref{lem:truncation}.  Each augmented state reachable from the origin is thus
determined by its position and its level-$\le2$ signature.  Let $H^*(z,a)$ denote the stop-aware score \eqref{eq:stop-score} computed with the optimal value $V$ in place of $V_\pi$.  For any deterministic stationary policy $\pi$ that depends only on the position (equivalently, on the position and the level-one signature, since $s^{(1)}=x$ here), we have $V_\pi(z)\leq H^*(z,\pi(x))$ at every reachable augmented state $z$ with position $x$.  Thus, its regret $V(z)-V_\pi(z)$ is at least $V(z)-H^*(z,\pi(x))$.  Since such a policy selects the same action at all augmented states with the same position,
\[
\mathrm{LB}:=
\max_x\ \min_a\ \max_{z\text{ at }x}
\bigl(V(z)-H^*(z,a)\bigr)
\]
is a lower bound on its worst-case regret over all reachable augmented states.  Table \ref{tab:separation} shows that $\mathrm{LB}>0$ for all tested values of $n$ and that it grows with $n$.  For $n=2$, exhaustive search over all $3^9$ position-only policies confirms that the bound is tight ($\mathrm{LB}=2.00$).  Stop-aware Chen policy iteration reached an optimal policy at every reachable augmented state within $3$--$5$ policy updates, well inside the bound $D=2n$ of Corollary \ref{cor:bounded-height} (Figure \ref{fig:exp2}).  Values never decreased at any state.  In 60 additional runs with random $\tau$ and $\beta$, an additional objective term $\kappa\tanh(\mathfrak A)$, random $n\in\{2,\dots,6\}$, and random initial policies, every run exhibited monotone improvement and reached optimality within $D$ policy updates (at most $0.75D$).

\begin{table}[t]
	\centering
	\caption{Experiment 2.  Certified lower bound on the worst-case regret of any policy that depends only on the position (or on the position and level one of the signature), for the signed-area objective.  $|\Z_{\mathrm{reach}}|$ is the number of augmented states reachable from the origin.  Stop-aware Chen policy iteration attains zero regret.}
	\label{tab:separation}
	\begin{tabular}{lccccccc}
		\toprule
		$n$ & 2 & 3 & 4 & 5 & 6 & 7 & 8\\
		\midrule
		positions & 9 & 16 & 25 & 36 & 49 & 64 & 81\\
		$|\Z_{\mathrm{reach}}|$ & 18 & 52 & 125 & 261 & 490 & 848 & 1377\\
		LB (position-only) & 2.00 & 7.75 & 21.00 & 44.75 & 82.00 & 135.75 & 209.00\\
		\bottomrule
	\end{tabular}
\end{table}

\subsection{Experiment 3: The terminal correction (Example \ref{ex:greedy-failure}, Proposition \ref{prop:perf-diff}, Theorem \ref{thm:finite-support}).}
\begin{figure}[t]
	\centering
	\begin{minipage}{0.49\linewidth}\centering
		\includegraphics[width=\linewidth]{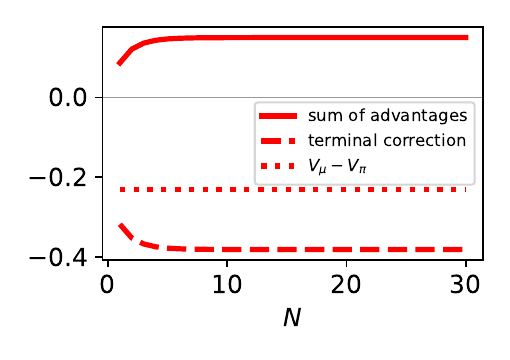}
		\caption{Experiment 3.  Decomposition of the value change into the sum of advantages and the terminal correction in Example \ref{ex:greedy-failure}, as a function of $N$.}
		\label{fig:exp3}
	\end{minipage}\hfill
	\begin{minipage}{0.49\linewidth}\centering
		\includegraphics[width=\linewidth]{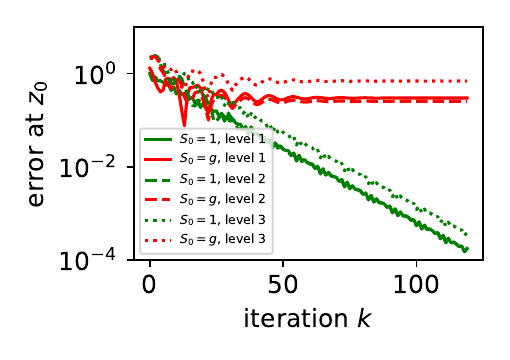}
		\caption{Experiment 4.  Signature evaluation errors at $z_0$ across signature levels under identity and non-identity initialization of the Chen recursion.}
		\label{fig:exp4}
	\end{minipage}
\end{figure}

For Example \ref{ex:greedy-failure}, Figure \ref{fig:exp3} shows the two terms of \eqref{eq:perf-diff} as functions of $N$.  The sum of advantages increases to $\sigma(2)-\sigma(1)\approx0.150$, while the terminal correction decreases to $\sigma(0)-\sigma(2)\approx-0.381$.  For every $N$, their sum equals the actual change in value $\sigma(0)-\sigma(1)\approx-0.231$.  We then apply the finite-support improvement of Theorem \ref{thm:finite-support} using the fixed support $K=\{z_0,z_c\}$, where $z_0=(\one,b_0)$ and $z_c$ is the augmented state reached by taking $\mathrm A$ from $z_0$.  At each iteration, greedy improvement is performed on
both states in $K$, leaving the policy unchanged elsewhere.  At the first iteration, the actions at $z_0$ and $z_c$ are changed to $\mathrm R$ and $\mathrm G$, respectively.  At the second iteration, the action at $z_0$ is changed to $\mathrm A$.  Consequently, the value at $z_0$ increases monotonically from $\sigma(1)$ to $\sigma(1.5)$ and finally attains the optimal value $\sigma(3)\approx0.953$.  In the two-state stopping example of Remark \ref{rem:stopscorematters}, ordinary greedy improvement with a tie-breaking rule that retains the current action stays at $e^{-1}$ for all iterations, whereas stop-aware improvement reaches $1$ after one iteration.

\subsection{Experiment 4: Evaluation without discounting (Proposition \ref{prop:evaluation}).}
A single-action system moves along the spiral $x_n=\rho^n(\cos n\theta,\sin n\theta)$ with $\rho=0.93$ and $\theta=0.7$.  Its path makes infinitely many moves but has finite length.  Iterating the Chen equation with truncation at level $3$ from $\Sfun_0\equiv\one$ converges at every level, geometrically at rate $\rho^k$.  From a constant $\Sfun_0\equiv g\neq\one$, it converges to the wrong limit $\Sfun^\pi\otimes g$, as predicted by \eqref{eq:eval-closed} (Figure \ref{fig:exp4}).

%% file: conclusion.tex
\section{Conclusion and future work}
\label{sec:conclusion}

We developed the optimality theory behind policy iteration for decision problems based on the Chen equation, in which the objective is an arbitrary functional of the signature of the trajectory.  The theory is organized around what survives the loss of additivity.  Existence of a uniformly optimal stationary policy on augmented states, safe improvement by finite modifications, exact identity-initialized evaluation, and monotone, finitely convergent stop-aware policy iteration on well-founded systems all hold with no assumption on $F$.  The failure of naive greedy improvement is caused by the absence of discounting rather than by non-additivity: it appears in exactly the same form in undiscounted additive problems.  Terminating and discounted (deterministic) MDPs are special cases, and in these cases the algorithms reproduce Howard's policy iteration.  An objective as simple as a signed area already lies outside the reach of policies on the original state space.

Several directions remain open.  (i) {\em Stochastic transitions.} We need to consider distributions of the signature, in analogy with distributional reinforcement learning \citep{bellemare2017distributional}.  (ii) {\em Learning.} The Chen equation provides a per-step learning signal through the increment $e^{x'-x}$ even when the objective is computed for the entire trajectory (it can thus avoild the issue of sparse terminal reward).  The sample complexity of temporal-difference learning of S-functions, approximation with truncated signatures or signature kernels, and deep reinforcement-learning algorithms built on the stop-aware update are the subject of ongoing work.

\paragraph{Disclosure of AI Assistance:} ChatGPT (GPT-6.2) and Claude (Opus 5.5) were used to assist in refining the manuscript and mathematical statements, as well as in developing the experimental code.  The authors reviewed and verified the resulting content.

%% file: appendix.tex
\section{Proof of Lemma \ref{lem:finite-length}}
\label{app:proofs-setting}

\begin{proof}
	\emph{Step 1: norm of a single segment.} For $v\in E$, level $k$ of $e^{v}$ is $v^{\otimes k}/k!$, and in the projective norm $\|v^{\otimes k}\|=\|v\|^k$.  Hence $\|(e^{v})^{(k)}\|=\|v\|^k/k!$.
	
	\emph{Step 2: norm of a finite product.} Let $v_1,\dots,v_m\in E$ with lengths $\ell_i=\|v_i\|$.  Expanding the product with \eqref{eq:tensor-product},
	\[
	\bigl(e^{v_1}\otimes\cdots\otimes e^{v_m}\bigr)^{(k)}=\sum_{\substack{k_1+\cdots+k_m=k\\k_i\ge0}}\frac{v_1^{\otimes k_1}}{k_1!}\otimes\cdots\otimes\frac{v_m^{\otimes k_m}}{k_m!}.
	\]
	By the triangle inequality and $\|a\otimes b\|\le\|a\|\|b\|$, its norm is at most
	\[
	\sum_{k_1+\cdots+k_m=k}\frac{\ell_1^{k_1}\cdots\ell_m^{k_m}}{k_1!\cdots k_m!}=\frac{(\ell_1+\cdots+\ell_m)^k}{k!},
	\]
	by the multinomial theorem.  Applied to the prefix $p_n=\Sig(x_0,\dots,x_n)$, this gives $\|p_n^{(k)}\|\le L^k/k!$ with $L:=\Len(P)$, and applied to the piece $q_{n,m}:=\Sig(x_n,\dots,x_m)$ it gives $\|q_{n,m}^{(k)}\|\le\ell_n^k/k!$, where $\ell_n:=\sum_{j\ge n}\|x_{j+1}-x_j\|$.
	
	\emph{Step 3: Cauchy property.} For $m>n$, Chen's identity gives $p_m=p_n\otimes q_{n,m}$, so $p_m-p_n=p_n\otimes(q_{n,m}-\one)$.  The element $q_{n,m}-\one$ has level zero equal to $0$.  Hence, for $k\ge1$,
	\[
	\|(p_m-p_n)^{(k)}\|=\Bigl\|\sum_{j=0}^{k-1}p_n^{(j)}\otimes q_{n,m}^{(k-j)}\Bigr\|\le\sum_{j=0}^{k-1}\frac{L^j}{j!}\,\frac{\ell_n^{k-j}}{(k-j)!}\le\Bigl(\sum_{j\ge0}\frac{L^j}{j!}\Bigr)\Bigl(\sum_{i\ge1}\frac{\ell_n^{i}}{i!}\Bigr)=e^{L}\bigl(e^{\ell_n}-1\bigr).
	\]
	The first equality uses the fact that the level zero of $q_{n,m}-\one$ is $0$; the first inequality uses the triangle inequality and the projective tensor norm bound, while the second follows by bounding the finite sum by the product of two nonnegative series.
	Since $L<\infty$, the tail sums satisfy $\ell_n\to0$, so the right-hand side tends to $0$ as $n\to\infty$, uniformly in $m>n$.  Each level $(p_n^{(k)})_n$ is therefore a Cauchy sequence in the finite-dimensional space $E^{\otimes k}$ and converges. Hence $\Sig_\infty(P)$ exists.
	
	\emph{Step 4: bounds.} The bound $\|p_n^{(k)}\|\le L^k/k!$ holds for all $n$ and hence also for the limit by continuity of the norm.  Applying the same argument to the tail $P_{\ge n}$, whose length is $\ell_n$, gives $\|\Sig_\infty(P_{\ge n})^{(k)}\|\le\ell_n^k/k!$.
\end{proof}

\section{Proofs for Section \ref{sec:representation}}
\label{app:proofs-representation}

\begin{proof}[Proof of Proposition \ref{prop:terminating}]
	{\em Structure of paths.} Suppose some non-terminal $y$ had an action with $g(y,a)=y$; repeating ``$a$'' forever would never reach $\mathcal T$, contradicting the assumption.  Likewise, if the transition graph restricted to $\Y\setminus\mathcal T$ contained a cycle, going around it forever would never reach $\mathcal T$.  Hence every action at a non-terminal state changes $y$, and every action sequence visits each non-terminal state at most once before entering $\mathcal T$.  Since $\iota$ is injective, a change of $y$ changes the position $x=(\iota(y),w)$, i.e., it is a move.  Once in $\mathcal T$, $g(y,a)=y$ and $r(y,a)=0$, so $f(x,a)=(\iota(y),w+0)=x$: every action is a self-loop. Therefore every path makes at most $D=|\Y\setminus\mathcal T|$ moves and then stays put.  In particular, every path is a finite Chen product, and Assumption \ref{ass:convergence} holds.
	
	{\em The objective.} Let $x_0=(\iota(y_0),0)$ and $x_{n+1}=f(x_n,a_n)$.  By \eqref{eq:pl-low}, level one of
	$\Sig_\infty((x_n))$ is $\sum_{n\ge0}(x_{n+1}-x_n)$ (note it exists because Assumption \ref{ass:convergence} holds), whose $w$-coordinate is $\sum_{n\ge0} r(y_n,a_n)$ (a finite sum, since $r=0$ after entering $\mathcal T$).  Hence $F(\Sig_\infty((x_n)))=\Phi(y_0,\mathbf a)$, which is condition (ii) of Definition \ref{def:chen-rep}.
	
	{\em Optimal value.} At $z=(s,(\iota(y),w))$ and for any future path $P$ from $(\iota(y),w)$, level one of $s\otimes\Sig_\infty(P)$ is $s^{(1)}+\Sig_\infty(P)^{(1)}$ by \eqref{eq:product-low}, so
	\[
	F\bigl(s\otimes\Sig_\infty(P)\bigr)=\langle e_w,s^{(1)}\rangle+\sum_{n\ge0} r(y_n,a_n).
	\]
	By \eqref{eq:open-loop}, taking the supremum over $P\in\Paths((\iota(y),w))$ gives 
	\[
	V(z)=\langle e_w,s^{(1)}\rangle+v^*(y).
	\]
	Because $\A$ is finite and every path makes at most $D$ moves before reaching an absorbing state, only finitely many cumulative rewards are possible.  Hence the supremum is attained.
\end{proof}

\begin{proof}[Proof of Proposition \ref{prop:discounted}]
	{\em Injectivity.} If $\iota(y,n)=\iota(y',n')$, then $\gamma^n=\gamma^{n'}$, hence $n=n'$, and then $\iota_0(y)=\iota_0(y')$, hence $y=y'$.
	
	{\em No self-loops.} Every action changes the clock coordinate from $\gamma^n$ to $\gamma^{n+1}\neq\gamma^n$, so every action is a move, and $\Paths(x)$ is the set of paths of all action sequences.
	
	{\em Step lengths.} A step from $(\gamma^n\iota_0(y),\gamma^n,w)$ to $(\gamma^{n+1}\iota_0(y'),\gamma^{n+1},w+\gamma^nr(y,a))$ has increment
	\[
	\bigl(\gamma^{n+1}\iota_0(y')-\gamma^n\iota_0(y),\ \gamma^{n+1}-\gamma^n,\ \gamma^nr(y,a)\bigr),
	\]
	whose norm is, by triangle inequality, at most $\gamma^n\bigl(\gamma\|\iota_0(y')\|+\|\iota_0(y)\|+(1-\gamma)+|r(y,a)|\bigr)\le K\gamma^n$ with $K:=2\max_y\|\iota_0(y)\|+1+\max_{y,a}|r(y,a)|$.  Here, $K$ is finite since $\Y$ and $\A$ are finite.  A path starting at clock $\gamma^{n_0}$ therefore has length at most $\sum_{j\ge0}K\gamma^{n_0+j}=K\gamma^{n_0}/(1-\gamma)<\infty$, and Lemma \ref{lem:finite-length} gives Assumption \ref{ass:convergence}.
	
	{\em The objective.} The $w$-coordinate of level one of $\Sig_\infty((x_n))$ is $\sum_{n\ge0}\gamma^n r(y_n,a_n)$, which is condition (ii) of Definition \ref{def:chen-rep}.
	
	{\em Optimal value.} At $z=(s,(\iota(y,n_0),w))$, a future path generated by actions $(a_j)$ from $y_0:=y$ has $w$-increment $\sum_{j\ge0}\gamma^{n_0+j}r(y_j,a_j)$.  By \eqref{eq:product-low} and \eqref{eq:open-loop},
	\[
	V(z)=\langle e_w,s^{(1)}\rangle+\gamma^{n_0}\sup_{\mathbf a}\sum_{j\ge0}\gamma^jr(y_j,a_j)=\langle e_w,s^{(1)}\rangle+\gamma^{n_0}v^*_\gamma(y).
	\]
	A stationary policy $\bar\pi$ on $\Y$ that is optimal for the discounted MDP attains $v^*_\gamma(y)$ from every $y$ \citep{puterman1994markov}.  Its lift $\pi(s,(\iota(y,n),w)):=\bar\pi(y)$ generates, from $z$, exactly the actions of $\bar\pi$ from $y$, so $V_\pi(z)=V(z)$ for every $z$.  This also proves Assumption \ref{ass:attainment}.
\end{proof}

\section{Proof of Theorem \ref{thm:finite-support}}
\label{app:proofs-improvement}

\begin{proof}
	{\em Second inequality.} For $z\in K$, $H_\pi(z,\mu(z))=H_\pi(z,a_z)\ge V_\pi(z)$ by the choice of $a_z$. For $z\notin K$, $\mu(z)=\pi(z)$ and $H_\pi(z,\pi(z))=V_\pi(z)$ by Lemma \ref{lem:incumbent}.
	
	{\em A chain of inequalities along moves.} Fix $z_0$, follow $\mu$, and write $z_n=(s_n,x_n)$. If step $n$ is a move, then by \eqref{eq:stop-score} and the second inequality,
	\begin{equation}\label{eq:fs-chain}
		V_\pi(z_{n+1})=H_\pi\bigl(z_n,\mu(z_n)\bigr)\ge V_\pi(z_n).
	\end{equation}
	Hence $V_\pi(z_1)\le V_\pi(z_2)\le\cdots$ as long as $\mu$ keeps moving.
	
	{\em Case 1: $\mu$ takes a self-loop for the first time at time $m$.} Then $\mu$ stays at $z_m$ forever, the future signature from $z_m$ is $\one$, and by Chen's identity $s_0\otimes\Sfun^\mu(z_0)=s_m$.  Hence
	\[
	V_\mu(z_0)=F(s_m)=H_\pi\bigl(z_m,\mu(z_m)\bigr)\ge V_\pi(z_m).
	\]
	If $m=0$, this reads $V_\mu(z_0)=H_\pi(z_0,\mu(z_0))$.  If $m\ge1$, the chain \eqref{eq:fs-chain} gives $V_\pi(z_m)\ge V_\pi(z_1)=H_\pi(z_0,\mu(z_0))$, where the last equality is \eqref{eq:stop-score} for the move at time $0$.  In both cases $V_\mu(z_0)\ge H_\pi(z_0,\mu(z_0))$.
	
	{\em Case 2: $\mu$ moves forever.} By Lemma \ref{lem:no-cycle}, the positions $x_0,x_1,\dots$ are pairwise distinct, so the augmented states $z_0,z_1,\dots$ are pairwise distinct.  Since $K$ is finite, only finitely many $z_n$ belong to $K$; let $N\ge1$ be larger than all such $n$.  For $n\ge N$, $\mu(z_n)=\pi(z_n)$, so the $\mu$-trajectory from $z_N$ coincides with the $\pi$-trajectory from $z_N$, and $V_\mu(z_N)=V_\pi(z_N)$.  By Lemma \ref{lem:one-step} (constancy of $V_\mu$ along its own trajectory) and \eqref{eq:fs-chain},
	\[
	V_\mu(z_0)=V_\mu(z_N)=V_\pi(z_N)\ge V_\pi(z_1)=H_\pi\bigl(z_0,\mu(z_0)\bigr).
	\]
	
	In both cases $V_\mu(z_0)\ge H_\pi(z_0,\mu(z_0))\ge V_\pi(z_0)$, with strict inequality if $H_\pi(z_0,\mu(z_0))>V_\pi(z_0)$.  Since $z_0$ was arbitrary, applying the result at $\Tr(z,a)$ and using \eqref{eq:Q-equals-V} gives $Q_\mu(z,a)=V_\mu(\Tr(z,a))\ge V_\pi(\Tr(z,a))=Q_\pi(z,a)$.
\end{proof}

\section{Proofs for Section \ref{sec:stop-aware}}
\label{app:proofs-stop}

\begin{proof}[Proof of Proposition \ref{prop:stop-unique}]
	Assumption \ref{ass:wf} implies Assumption \ref{ass:convergence}, so Lemma \ref{lem:inherit} is available.  Let $z=(s,x)$, and denote by $R(z)$ the right-hand side of \eqref{eq:stop-bellman}.
	
	{\em $R(z)\le V(z)$.} For a self-loop $a$, the policy that takes $a$ at $z$ stays at $z$ forever and obtains $F(s)$, so $F(s)\le V(z)$.  For a move $a$, $V(\Tr(z,a))\le V(z)$ by part 1 of Lemma \ref{lem:inherit}.
	
	{\em $V(z)$ is attained in $R(z)$.} Take $\pi\in\Opt(z)$ (it can be taken because of Assumption \ref{ass:attainment}).  If $\pi(z)$ is a self-loop, then $V(z)=V_\pi(z)=F(s)$, which is the term of $a=\pi(z)$.  If $\pi(z)$ is a move, part 2 of Lemma \ref{lem:inherit} gives $V(z)=V(\Tr(z,\pi(z)))$, again the term of $a=\pi(z)$.  Hence $V(z)=R(z)$ and the maximum is attained.
	
	{\em Uniqueness.} Let $U$ be a real-valued solution of \eqref{eq:stop-bellman}.  For positions, write $x'\lhd x$ if $x'$ can be reached from $x$ by a finite, nonempty sequence of moves.  An infinite chain $x_0\rhd x_1\rhd x_2\rhd\cdots$ would concatenate to an infinite sequence of moves, which Assumption \ref{ass:wf} forbids; so $\lhd$ is well-founded, and we may argue by well-founded induction on $x$.  Suppose $U(s',x')=V(s',x')$ for all $s'\in\G$ and all $x'\lhd x$.  For any $s$, the right-hand side of \eqref{eq:stop-bellman} at $(s,x)$ involves only $F(s)$ and values at augmented states $\Tr(z,a)$ whose positions $f(x,a)$ satisfy $f(x,a)\lhd x$.  These values agree for $U$ and $V$, so the right-hand sides agree, and $U(s,x)=V(s,x)$.  (The base case is included: if no position is $\lhd x$, every action at $x$ is a self-loop and both sides equal $F(s)$.)
\end{proof}

\begin{proof}[Proof of Theorem \ref{thm:wf-monotone}]
	Write $\pi=\pi_k$ and $\mu=\pi_{k+1}$, so that $H_\pi(z,\mu(z))=\max_aH_\pi(z,a)$ for every $z$.  Fix $z_0$ and follow $\mu$.  By Assumption \ref{ass:wf}, the $\mu$-trajectory makes finitely many moves, say at times $0,\dots,m-1$, and then takes a self-loop at $z_m$, where it stays forever.
	
	At each move $n<m$, by \eqref{eq:stop-score} and Lemma \ref{lem:incumbent},
	\[
	V_\pi(z_{n+1})=H_\pi\bigl(z_n,\mu(z_n)\bigr)=\max_aH_\pi(z_n,a)\ge H_\pi\bigl(z_n,\pi(z_n)\bigr)=V_\pi(z_n).
	\]
	At the final state, $\mu(z_m)$ is a self-loop, so
	\[
	V_\mu(z_0)=F(s_m)=H_\pi\bigl(z_m,\mu(z_m)\bigr)=\max_aH_\pi(z_m,a)\ge V_\pi(z_m).
	\]
	If $m=0$, this gives $V_\mu(z_0)=\max_aH_\pi(z_0,a)$.  If $m\ge1$, chaining gives $V_\mu(z_0)\ge V_\pi(z_m)\ge\cdots\ge V_\pi(z_1)=H_\pi(z_0,\mu(z_0))=\max_aH_\pi(z_0,a)$.  In both cases $V_\mu(z_0)\ge\max_aH_\pi(z_0,a)\ge H_\pi(z_0,\pi(z_0))=V_\pi(z_0)$.  Finally, $Q_\mu(z,a)=V_\mu(\Tr(z,a))\ge V_\pi(\Tr(z,a))=Q_\pi(z,a)$ by \eqref{eq:Q-equals-V}.
\end{proof}

\begin{proof}[Proof of Theorem \ref{thm:wf-pointwise}]
	{\em $m(z)$ is well defined.} By Assumption \ref{ass:attainment} some $\pi\in\Opt(z)$ exists; its path makes finitely many moves by Assumption \ref{ass:wf}.  So the set of move counts of optimal paths is a nonempty subset of $\N$ and has a least element.
	
	{\em Backward induction inside policy iteration.} Let $m=m(z)$ and let $z=z_0\xrightarrow{a_0}z_1\xrightarrow{a_1}\cdots\xrightarrow{a_{m-1}}z_m$ be an optimal path with $m$ moves, followed by a self-loop $a_{\mathrm{stop}}$ at $z_m$.  By the part 2 of Lemma \ref{lem:inherit} applied along the optimal policy, $V(z_i)=V(z)$ for $0\le i\le m$, and $V(z_m)=F(s_m)$ because the path stops at $z_m$.  We show by induction on $j=0,1,\dots,m$ that
	\[
	V_{\pi_{j+1}}(z_{m-j})=V(z_{m-j}).
	\]
	{\em $j=0$:} By Theorem \ref{thm:wf-monotone}, $V_{\pi_1}(z_m)\ge\max_aH_{\pi_0}(z_m,a)\ge H_{\pi_0}(z_m,a_{\mathrm{stop}})=F(s_m)=V(z_m)$; and $V_{\pi_1}(z_m)\le V(z_m)$ by definition of $V$.\\
	{\em $j-1\to j$:} The action $a_{m-j}$ is a move from $z_{m-j}$ to $z_{m-j+1}$, so
	\[
	V_{\pi_{j+1}}(z_{m-j})\ge\max_aH_{\pi_j}(z_{m-j},a)\ge H_{\pi_j}(z_{m-j},a_{m-j})=V_{\pi_j}(z_{m-j+1})=V(z_{m-j+1})=V(z_{m-j}),
	\]
	using Theorem \ref{thm:wf-monotone}, \eqref{eq:stop-score}, and the induction hypothesis; the reverse inequality is again the definition of $V$.\\
	With $j=m$ we obtain $V_{\pi_{m+1}}(z)=V(z)$, and by Theorem \ref{thm:wf-monotone} the value at $z$ cannot decrease afterwards, so $V_{\pi_k}(z)=V(z)$ for all $k\ge m+1$.
	
	{\em Stabilization of the action.} Suppose $V_{\pi_k}(z)=V(z)$.  By Lemma \ref{lem:incumbent}, $H_{\pi_k}(z,\pi_k(z))=V(z)$.  For every action $a$, $H_{\pi_k}(z,a)\le V(z)$: for a self-loop $H_{\pi_k}(z,a)=F(s)\le V(z)$, and for a move $H_{\pi_k}(z,a)=V_{\pi_k}(\Tr(z,a))\le V(\Tr(z,a))\le V(z)$ by \eqref{eq:stop-bellman}.  Hence the current action is a maximizer and is kept during \textbf{Improvement} in Algorithm \ref{alg:stop-aware-pi}; and $V_{\pi_{k+1}}(z)=V(z)$, so the argument repeats.
\end{proof}

\begin{proof}[Proof of Corollary \ref{cor:bounded-height}]
	{\em Assumptions.} An infinite sequence of moves would give paths with arbitrarily many moves, contradicting $h\le D$; so Assumption \ref{ass:wf} holds.  Every element of $\Paths(x)$ is determined by at most $D$ moves followed by a constant tail, and $\A$ is finite, so $\Paths(x)$ is finite; hence the supremum in \eqref{eq:open-loop} is a maximum, and Assumption \ref{ass:attainment} holds.  The maxima in Algorithm \ref{alg:stop-aware-pi} exist because $\A$ is finite.
	
	{\em Induction on height.} We show: for $j=0,1,\dots,D$, $V_{\pi_j}(z)=V(z)$ for every $z=(s,x)$ with $h(x)\le j$.\\
	{\em $j=0$:} If $h(x)=0$, every action at $x$ is a self-loop, so every policy, in particular $\pi_0$, stays at $z$ and obtains $F(s)=V(z)$.\\
	{\em $j\to j+1$:} Let $h(x)=j+1$. For every move $a$, the successor position has height at most $j$, so by the induction hypothesis $H_{\pi_j}(z,a)=V_{\pi_j}(\Tr(z,a))=V(\Tr(z,a))$; for every self-loop, $H_{\pi_j}(z,a)=F(s)$.\\
	Comparing with \eqref{eq:stop-bellman}, $\max_aH_{\pi_j}(z,a)=V(z)$, and Theorem \ref{thm:wf-monotone} gives $V_{\pi_{j+1}}(z)\ge V(z)$, hence equality. States of height $\le j$ remain optimal at iteration $j+1$ by the monotonicity of Theorem \ref{thm:wf-monotone}.

	Taking $j=D$ gives $V_{\pi_D}=V$, and then $Q_{\pi_D}(z,a)=V_{\pi_D}(\Tr(z,a))=V(\Tr(z,a))=Q^*(z,a)$.
\end{proof}

\section{Experimental details}
\label{app:experiments}

Every number in Section \ref{sec:experiments} is produced by \texttt{run\_all.sh}, which runs in a few minutes on a laptop CPU; no randomness other than the fixed seeds is involved.

\paragraph{Experiment 1.} Discounted MDP: $g(y,a)$ uniform on $\Y$; $r$ uniform on $[-1,1]$; $\iota_0(y)=y\in\R$; initial policy uniform at random.  Chen evaluation uses a forward rollout of $H=300$ steps ($\gamma^{300}<2\times10^{-14}$), which is equivalent to $H$ iterations of the identity-initialized Chen recursion, with signatures truncated at level $2$ in $\R^3$.  Action-conditioned values are computed from the Chen equation $Q_\pi(z,a)=F(e^{x'-x}\otimes\Sfun^\pi(z'))$.  In both algorithms, the current action is retained unless the maximum score exceeds its score by more than $10^{-12}$; otherwise, the first maximizing action is selected.  

Terminating undiscounted MDP: $\Y=\{0,\dots,39\}$ with terminal state $39$; $g(y,a)$ is uniform on $\{y+1,\dots,\min(39,y+4)\}$ for $y<39$; $\iota_0(y)=y$; $r$ uniform on $[-1,1]$ at nonterminal states and zero at the terminal state.  All actions at the terminal state are self-loops.  The initial policy is uniform at random.  Signature evaluation uses exact finite products at level $2$ in $\R^2$. 

The 10 discounted instances and 20 terminating instances are drawn sequentially from a single random number generator with seed $0$.

\paragraph{Experiment 2.} Augmented states are enumerated from $(\one,(0,0))$ by applying all actions, and they are identified by position and level-$\le2$ signature, which is exact by Lemma \ref{lem:truncation}.  The optimal value is computed from \eqref{eq:stop-bellman} in order of increasing height, which is valid by Proposition \ref{prop:stop-unique}.  Policies are evaluated by the Chen equation, again in order of increasing height (part 3 of Proposition \ref{prop:evaluation}).  The action order for the selection rule is $(\mathrm S,\mathrm R,\mathrm U)$.  The tolerance for policy improvement is $10^{-12}$, and optimality is assessed using a maximum value difference of less than $10^{-9}$.  Initial policies: ``stop'' takes $\mathrm S$ everywhere; ``right-then-up'' takes $\mathrm R$ until the boundary and then $\mathrm U$.  Random trials (seed $1$) draw $n\in\{2,\dots,6\}$, $\tau\in[-n^2/2,n^2/2]$, $\beta\in[0,2]$, and $\kappa\in[-3,3]$ uniformly, and select the initial action independently and uniformly at each augmented state.

\paragraph{Experiments 3 and 4.} The quantities are computed directly from the definitions with level-$2$ (Experiment 3) and level-$3$ (Experiment 4) signatures.  In Experiment 4, reference signature is computed as the product of $4000$ signature increments.  The two initializations are $\Sfun_0(z)=\one$ and $\Sfun_0(z)=e^{(0.3,-0.2)}$ for all $z$. The Chen recursion is performed for $120$ iterations on $522$ consecutive states, with the last state held fixed at its initial value $\Sfun_0$.